# Single-Crystal Epitaxial α-Ta(111) and α-Ta(110) Films on c- and a-Plane Sapphire by Sputter Epitaxy

Nate Price[1], José Gutiérrez-Londoño[2], Carlos A. Corona-García[2], Rodrigo Ponce-Pérez[2], Kurt Eyink[3], Jonathan Guerrero-Sánchez[2], Joseph P. Corbett[1*]

1. Miami University, Department of Physics, Oxford, Ohio 45056, USA
2. Centro de Nanociencias y Nanotecnología, Universidad Nacional Autónoma de México, Apartado Postal 14, Ensenada, Baja California, C.P. 22800, México
3. Materials and Manufacturing Directorate, Air Force Research Laboratory, Wright-Patterson Air Force Base, Dayton, Ohio 45433, USA

* Corresponding author: corbetj5@miamioh.edu

## Abstract

Tantalum films underpin some of the lowest-loss superconducting circuits, yet it remains unsettled whether sputtered α-Ta can be grown as a single crystal containing one in-plane variant across a macroscopic film, and what atomic structure its interface with sapphire adopts. We grow α-Ta by DC magnetron sputter epitaxy under ultrahigh vacuum on c-plane and a-plane sapphire at 650 °C and anneal the films in situ at 1000 °C for 25 h and 15 h, respectively, obtaining α-Ta(111) on $Al_2O_3(0001)$ and α-Ta(110) on $Al_2O_3(11\bar{2}0)$. Symmetric and asymmetric X-ray diffraction, rocking curves, pole figures, and reciprocal space maps show a single out-of-plane orientation, a single in-plane variant, and no β-Ta in either film. In the α-Ta(111) film, a single {222} pole triad rotated by 60° from the sapphire {024} poles excludes the 180° rotation twin and fixes the in-plane relationship $\alpha\text{-Ta}\langle 1\bar{1}0\rangle \parallel Al_2O_3\langle 11\bar{2}0\rangle$, and the 222 rocking curve has a width of 0.278°. In the α-Ta(110) film, the coincidence of the α-Ta 121 and $Al_2O_3$ $30\bar{3}0$ reflections and the azimuthal offset of the α-Ta {200} poles fix the three-dimensional registry $\alpha\text{-Ta}(110) \parallel Al_2O_3(11\bar{2}0)$ with $\alpha\text{-Ta}\langle 111\rangle \parallel Al_2O_3[0001]$, and the pole figure contains only one of the two variants this registry permits, excluding the variant rotated by 70.5° that has been reported for sputtered films; its rocking curve consists of a 0.057° coherent component superimposed on a broad diffuse base characteristic of semicoherent bcc/sapphire interfaces. X-ray reflectivity resolves a native oxide, the Ta layer, and an interfacial layer of intermediate electron density, and atomic force microscopy resolves monolayer steps on the (110) surface. First-principles calculations of both interfaces identify the lowest-energy interfacial configurations and their dependence on the Ta and O chemical potentials, show that interfacial Ta–O bonding varies between ionic and covalent character with sapphire termination, and find the migration of substrate oxygen into the Ta film to be energetically unfavorable. Together with the oxygen-controlled orientation selection established in a companion growth map, these results define a sputter-epitaxy route to single-variant α-Ta in two orientations with structurally specified interfaces.

# I. INTRODUCTION

Tantalum has become a leading material for low-loss superconducting circuits. Replacing Nb with Ta in two-dimensional transmon qubits raised both their lifetimes and coherence times above 0.3 ms [1], lifetimes approaching 0.5 ms followed [2], and Ta transmons on high-resistivity Si have since reached 1.68 ms [3], while Ta-based on-chip quantum memories reach energy-relaxation times of 1.0–1.4 ms [4]. In Ta circuits on sapphire, loss is dominated by two-level systems (TLSs) with comparable contributions from surface and bulk dielectrics [5]. Attention has accordingly turned to three regions of the film. The native oxide has been profiled chemically [6], shown to be stable and low-loss on $\alpha$-Ta(110) [7], and replaced by in situ passivation layers [8]. The metal–substrate interface has been found to host an intermixed layer in some films [9] and to be the dominant source of excess microwave loss in epitaxial $\alpha$-Ta(111) grown directly on c-plane sapphire [10]. The microstructure of the film, which is fixed during growth and subsequent processing, is the third region and the subject of this work.

Thin films of Ta adopt two crystal structures, body-centered cubic (bcc) $\alpha$-Ta and tetragonal $\beta$-Ta, the latter first identified in Ta films by Read and Altman [11]. $\alpha$-Ta nucleated on Nb underlayers superconducts near 4.3 K with a low-temperature resistivity of about 6 $\mu\Omega$ cm, whereas $\beta$-Ta has a resistivity of 150–170 $\mu\Omega$ cm and does not superconduct above 1 K [12–14]. On sapphire, $\alpha$-Ta grows in two out-of-plane orientations whose selection depends on both the substrate plane and the growth environment. On a-plane sapphire, $Al_2O_3(11\bar{2}0)$, refractory bcc metals including Ta grow (110)-oriented in an approximately layer-by-layer mode [15,16], a behavior also observed for $\alpha$-Ta grown by wafer-scale sputtering [17]. On c-plane sapphire, $Al_2O_3(0001)$, both $\alpha$-Ta(110) and $\alpha$-Ta(111) occur. Films with a single (110) out-of-plane orientation grown at 1150 °C consist of grains with one of three in-plane orientations [18]; sputtered films grown at high base pressure contain three azimuthal (110) domains, whereas films grown at low base pressure become (111)-oriented after an initial (110) growth stage [19]; and fully (111)-oriented films have been sputtered on c-plane sapphire at thermocouple temperatures of roughly 600–800 °C [10,20,21]. The closely related Nb/sapphire system shows the same dichotomy, with Nb(111) on c-plane sapphire at 900 °C giving way to Nb(110) at 1100 °C [22]. In a companion study, we mapped the phase and orientation of sputtered Ta on c-plane sapphire against substrate temperature and oxygen supply, and found that $\alpha$-Ta(110) dominates under the ultrahigh-vacuum baseline from 300 to 900 °C, that an $O_2$ partial pressure of only $2.5 \times 10^{-9}$ Torr (an oxygen-to-Ta impingement flux ratio of $2\Phi O_2/\Phi Ta = 2.2 \times 10^{-4}$ at the 1.49 nm $s^{-1}$ deposition rate of that study) switches the dominant orientation to $\alpha$-Ta(111) between 300 and 700 °C, and that substantial $\beta$-Ta appears only at the highest oxygen dose and is absent at 900 °C [23]. Trace oxygen therefore selects the out-of-plane orientation of $\alpha$-Ta on c-plane sapphire, which raises the question addressed here: whether, once the orientation is selected, the in-plane structure can be brought to a single variant across the film.

Answering that question requires diffraction measurements that are sensitive to in-plane order. Symmetric $\theta$–$2\theta$ scans identify the out-of-plane orientation but are blind to rotational variants, twins, and in-plane mosaic; rocking curves measure the tilt distribution of the diffracting planes; $\varphi$ scans and pole figures of reflections inclined to the surface normal count the in-plane variants and twins; and reciprocal space maps separate lattice strain from tilt [24–26]. Table I summarizes how these measurements have been applied to α-Ta on sapphire. For α-Ta(110) on a-plane sapphire, a φ scan of the {101} reflections of MBE-grown films showed four peaks and no twist domains [16]; wafer-scale sputtered films were characterized by θ–2θ scans and by the common alignment of rectangular surface grains, with the epitaxial relationship α-Ta$[1\bar{1}1] \parallel Al_2O_3[0001]$ inferred from interfacial geometry [17]; and 30 nm films sputtered at 700 °C combined rocking-curve widths of 0.017–0.024° with φ scans revealing two in-plane variants rotated by 70.5° relative to one another, one of them dominant [8]. For α-Ta(110) on c-plane sapphire, three in-plane domain types related by 0° and ±60° rotations about the film normal have been identified by diffraction and microscopy [18,27], and six rotational domains form when the sapphire surface is damaged by an Ar plasma before growth [10]. For α-Ta(111) on c-plane sapphire, a {110} pole figure containing three peaks separated by 120° established a single orientation in sputtered films [10], whereas other studies relied on θ–2θ widths together with the orientation of triangular surface features in electron micrographs [20] or on out-of-plane diffraction and reflectivity alone [21]. Rocking curves of α-Ta(111) have, to our knowledge, not been reported. The literature therefore establishes single orientations in individual cases but also shows that sputtered α-Ta(110) on a-plane sapphire can contain a second variant, and no single sputtering process has been shown to produce single-variant films in both orientations with the combination of pole figures, rocking curves, and reciprocal space maps needed to quantify in-plane order, mosaic, and strain.

**TABLE I.** Reported crystallographic characterization of epitaxial α-Ta on sapphire. RC, rocking curve (ω scan); θ–2θ widths are not rocking-curve widths and are listed separately.

| Film / substrate | Growth | Out-of-plane probe | In-plane probe and result | Width reported | Reference |
| --- | --- | --- | --- | --- | --- |
| α-Ta(110) / a-plane | MBE, 550 °C | θ–2θ | φ scan of {101}: four peaks, no twist domains | θ–2θ FWHM 0.07–0.12° | [16] |
| α-Ta(110) / a-plane | Sputtered, 700 °C, 200 nm | θ–2θ | None by diffraction; aligned rectangular grains in AFM | Not reported | [17] |
| α-Ta(110) / a-plane | Sputtered, 700 °C, 30 nm | θ–2θ, RC | φ scan of {101}: two variants rotated by 70.5°, one dominant | RC 0.017–0.024° | [8] |
| α-Ta(110) / c-plane | Sputtered, with and without Nb nucleation | θ–2θ with sample rotation | Three domain types (0°, ±60°) | 110 θ–2θ width 0.18–0.27° | [27] |
| α-Ta(110) / c-plane | 1150 °C | Single (110) orientation | Three in-plane orientations; grains ≥ 2 μm | Not stated in abstract | [18] |
| α-Ta(110) and (111) / c-plane | Sputtered, high vs low base pressure | XRD | Three azimuthal (110) domains; (111) after initial (110) growth | Not stated in abstract | [19] |

| Film / substrate | Growth | Out-of-plane probe | In-plane probe and result | Width reported | Reference |
| --- | --- | --- | --- | --- | --- |
| α-Ta(111) / c-plane | Sputtered, 630 °C (thermocouple) | Specular XRD | φ scans; {110} pole figure with three peaks at 120° | Not reported | [10] |
| α-Ta(110) / plasma-damaged c-plane | Sputtered, 630 °C (thermocouple) | Specular XRD | Pole figure: six rotational domains | Not reported | [10] |
| α-Ta(111) / c-plane | Sputtered, 625–800 °C | θ–2θ with φ rotation | Orientation of triangular features in SEM; no φ scan or pole figure | θ–2θ width 0.22–0.24° | [20] |
| α-Ta(111) / c-plane | Sputtered, 650 °C, 2–250 nm | θ–2θ, XRR | None | 222 θ–2θ width 0.2° (thickest films) | [21] |
| **α-Ta(111) / c-plane** | **Sputtered 650 °C + 1000 °C, 25 h** | **θ–2θ, asymmetric 321, RSM** | **{222} pole figure referenced to $Al_2O_3$ 024: single variant, no twin; in-plane relationship and twin sense fixed** | **RC 0.278°** | **This work** |
| **α-Ta(110) / a-plane** | **Sputtered 650 °C + 1000 °C, 15 h** | **θ–2θ, asymmetric 121, RSM** | **Pole figure: single variant, 70.5° variant absent** | **RC 0.057° coherent component on diffuse base** | **This work** |

Single-variant films matter because the relation between microstructure and loss in Ta remains unsettled. TLS loss in α-Ta(110) on c-plane sapphire scaled approximately with defect densities gauged by the width of the 110 reflection and by domain size [27], whereas devices on c-plane sapphire with grain areas of 924 and 1700 $nm^2$ showed no statistically significant difference in performance [28], and α-Ta grown at room temperature on Nb-seeded Si reached resonator quality factors comparable to those of high-temperature films despite a higher density of oxygen-rich grain boundaries [29]. Epitaxial α-Ta(111) has shown no loss advantage over (110) films [30], and α-Ta(111) grown directly on c-plane sapphire showed internal quality factors near $8 \times 10^3$, whereas the same film grown on a 5 nm Nb interlayer or (110)-textured Ta grown on plasma-damaged sapphire exceeded $3 \times 10^5$; because contamination and interfacial reaction were ruled out, the loss was attributed to the structure of the epitaxial Ta/sapphire interface, whose microscopic mechanism was left open [10]. Films free of grain and variant boundaries remove microstructure as a variable and isolate the interface, but the interface itself is not settled at the atomic scale. An intermixed Al–O–Ta layer about 0.65 nm thick has been resolved in some Ta/sapphire films, with density functional theory (DFT) indicating that the interface structure is set by the oxygen content of the sapphire surface before deposition [9]; (110) films grown at 1150 °C show sharp interfaces without detectable intermixing [18]; and sputter-epitaxial (111) films contain a 0.88 nm pseudomorphic Ta layer at the substrate [21]. For Nb on sapphire, whose epitaxy has been studied extensively [31], first-principles calculations showed that the equilibrium structure and adhesion of the interface depend on the oxygen partial pressure [32]. For α-Ta, the thermodynamically preferred interfacial configurations of each orientation, the character of their Ta–O bonding, and the stability of the interface against oxygen migration from the substrate have not been established, even though the companion growth map shows that oxygen is the variable that selects the orientation.

Here we grow α-Ta by DC magnetron sputter epitaxy under ultrahigh vacuum on c-plane and a-plane sapphire at 650 °C and anneal the films in situ at 1000 °C, producing α-Ta(111) and α-Ta(110) films, respectively. Symmetric and asymmetric diffraction, rocking curves, pole figures, and reciprocal space maps determine the out-of-plane and in-plane orientation, the number of in-plane variants, the lattice parameters, and the mosaic structure of each film over the irradiated area. In the (111) film, the pole figure excludes the rotation twin, and comparison with substrate poles recorded on the same sample fixes both the in-plane relationship and the twin sense of the film. In the (110) film, the pole figure excludes the 70.5° variant observed in other sputtered films, while the co-location of film and substrate reflections in the asymmetric scan fixes the complete three-dimensional epitaxial relationship. The rocking curve of the (110) film resolves into a coherent and a diffuse component whose interpretation follows the established description of semicoherent Nb/sapphire interfaces. X-ray reflectivity (XRR) resolves the native oxide, the Ta layer, and an interfacial layer, and atomic force microscopy (AFM) resolves atomic terraces on both surfaces. DFT calculations of the α-Ta(111)/$Al_2O_3$(0001) and α-Ta(110)/$Al_2O_3(11\bar{2}0)$ interfaces identify the lowest-energy configurations and their dependence on the Ta and O chemical potentials, characterize the ionic and covalent character of interfacial Ta–O bonding for different sapphire terminations, and show that the migration of substrate oxygen into the film is unfavorable. The results define a sputter-epitaxy route to single-variant α-Ta in two orientations with structurally specified interfaces, which is the prerequisite for isolating the contribution of interfacial crystallography to microwave loss.

# II. METHODS

## A. Film growth

Films were grown in a custom ultrahigh-vacuum (UHV) sputter-epitaxy system with a base pressure of $1 \times 10^{-10}$ Torr, the same system used for the companion growth map [23]. A 1.33 in. diameter Ta target (99.99%, Plasma Materials Inc.) was sputtered with 100 W of DC power in 32 mTorr of Ar. c-plane and a-plane sapphire substrates (MTI Corp.) were mounted in direct contact with a resistive heater, annealed at up to 1200 °C for 1–2 h, and cooled to the deposition temperature of 650 °C, which corresponds to a homologous temperature $T_h = T/T_m = 0.28$ using $T_m = 3290$ K [33]. Residual gases up to 110 amu were monitored with a residual gas analyzer (Extorr), and the partial pressures of oxygen-bearing species remained below $1 \times 10^{-9}$ Torr. The deposition rate, determined by using the AFM as a profilometer on lift-off films, was 2.94 nm $s^{-1}$. This rate corresponds to a Ta arrival flux $\Phi Ta = \rho N_a r/M = 1.63 \times 10^{16}$ atoms $cm^{-2}$ $s^{-1}$, so that an $O_2$ partial pressure of $1 \times 10^{-9}$ Torr corresponds to an oxygen-to-Ta impingement flux ratio $2\Phi_{O_2}/\Phi_{Ta} = 4.4 \times 10^{-5}$ and $1 \times 10^{-8}$ Torr to $4.4 \times 10^{-4}$ [23].

After deposition, the substrate temperature was raised to 1000 °C ($T_h = 0.39$) and held under UHV for durations between 0 and 25 h before the films cooled in vacuum. This work reports the film grown on c-plane sapphire and annealed for 25 h and the film grown on a-plane sapphire and annealed for 15 h, which were the films in the series that exhibited a single in-plane variant. XRR gives Ta-layer thicknesses of 56.9 and 46.6 nm for the (111) and (110) films, respectively (Sec. III D).

## B. Structural characterization

X-ray diffraction (XRD) and XRR were measured on a Rigaku SmartLab diffractometer with Cu $K\alpha_1$ radiation ($\lambda = 1.5406$ Å), a 1 mm source slit, and receiving slits of 0.1 and 1 mm. Symmetric coupled $\theta$–$2\theta$ scans were recorded from $2\theta = 5°$ to $115°$. Asymmetric coupled scans were recorded about the $\alpha$-Ta 321 reflection of the (111) film, which is inclined by 22.2° from [111], and about the $\alpha$-Ta 121 reflection of the (110) film, which is inclined by 30.0° from [110]. Rocking curves ($\omega$ scans) were recorded on the $\alpha$-Ta 222 and 110 reflections. Pole figures were recorded at the Bragg angles of $\alpha$-Ta 222 and $Al_2O_3$ 024 ($2\theta = 52.55°$) for the (111) film and of $\alpha$-Ta 200 and $Al_2O_3$ 300 ($2\theta = 68.21°$) for the (110) film by stepping the azimuth $\varphi$ through 360° and the instrument tilt $\alpha$ from 90° to 0°. Because $\alpha$ is measured from the sample surface, the tilt of each pole from the surface normal is $\psi = 90° - \alpha$. The pole figures are plotted with $\alpha$ as the radial coordinate, so the surface normal ($\alpha = 90°$) lies at the center and the sample plane ($\alpha = 0°$) at the rim; pole positions read from the figures are therefore reported as $\alpha$ and converted to $\psi$ for comparison with the angles between lattice planes of the film and substrate. Reciprocal space maps (RSMs) were recorded about $\alpha$-Ta 222 and $Al_2O_3$ 00012 for the (111) film and about $\alpha$-Ta 110 and $Al_2O_3$ $11\bar{2}0$ for the (110) film. Rocking-curve widths are reported as measured; the angular resolution in $\omega$, bounded by the rocking curve of the substrate reflection recorded in the same configuration, is 0.02. The $\alpha$-Ta 110 rocking curve was decomposed by least-squares fitting in Fityk [34] into a sharp coherent component described by a Voigt function, a diffuse component described by a Lorentzian-squared function (a Pearson VII function with exponent 2; Sec. IV C), and a separate Voigt component for the satellite; component widths are the FWHMs of the fitted functions, and intensity ratios are ratios of their fitted areas. XRR spectra were fitted with a three-layer model (native oxide, Ta, interfacial layer) on a semi-infinite sapphire substrate using Rigaku’s native software. Surface morphology was imaged by contact-mode AFM (AFM Workshop).

## C. Density functional theory

### *1. $\alpha$-Ta(111)/$Al_2O_3$(0001)*

The structural and thermodynamic properties of the $\alpha$-Ta(111)/$Al_2O_3$ interface have been investigated using first-principles calculations, within the Density Functional Theory (DFT) framework as implemented in the Vienna Ab Initio Simulation Package (VASP) code [35,36]. The electron-ion interactions were treated using the Projector Augmented Wave (PAW) method [37], with an optimized energy cutoff of 360 eV. The exchange-correlation energy is treated according to the generalized gradient approximation (GGA) with the Perdew-Burke-Ernzerhof (PBE) parametrization [38]. To model the surfaces of $\alpha$-Ta(111) and $Al_2O_3$, the bulk structures were first optimized, resulting in a lattice parameter of 3.33 Å for α-Ta and lattice parameters of $a$, $b$ = 4.80 Å and $c$ = 13.12 Å for $Al_2O_3$, which are in good agreement with experimental values. The α-Ta bulk structure was projected along the [111] direction, and the film was grown along the *c*-axis, resulting in 16 atomic layers. A ~23 Å vacuum gap was included to preclude undesirable interactions, and a structural relaxation was performed. For the $Al_2O_3$ surface, a ~23 Å vacuum gap was also added to the bulk-based structure, and structural relaxation was carried out using selective dynamics, with the bottom four layers (three Al atoms and six O atoms) fixed to simulate the substrate behavior. Additionally, an alternative atomic configuration was designed by removing one Al atom from the surface, resulting in a clean/dry Al vacancy reconstructed (0001) surface [39]. The α-Ta(111)/$Al_2O_3$ interface was simulated using the supercell method, considering a 1 × 1 slab periodicity for both surfaces. The α-Ta(111) film was deposited along the *c*-axis of the $Al_2O_3$ surface, with a lattice mismatch of approximately 2.0% for the PBE lattice parameters (1.8% for the experimental lattice parameters). A vacuum region of approximately 15 Å was added above the interface to prevent interactions with its periodic image. Three distinct atomic configurations were considered for the epitaxial growth of the α-Ta film on the two designed $Al_2O_3$ surfaces, resulting in six models, each containing 12 Al (11 Al in the vacancy models), 18 O, and 16 Ta atoms. The Brillouin zone was sampled using a 7 × 7 × 1 *k*-points grid centered at the Γ high-symmetry point. To reach geometry optimization, the energy differences and force components were required to be less than $1.0 \times 10^{-4}$ eV and 0.01 eV/Å, respectively.

### *2. α-Ta(110)/$Al_2O_3(11\bar{2}0)$*

A similar procedure was employed to model the α-Ta(110) and $Al_2O_3(11\bar{2}0)$ surfaces. The α-Ta bulk structure was projected along the [110] direction and rotated ~35°, and $Al_2O_3(11\bar{2}0)$ bulk structure was projected along the $[11\bar{2}0]$ direction. Lattice parameters were compared, and the unit cells of both α-Ta and $Al_2O_3$ were expanded until a suitable lattice mismatch was achieved, approximately 3.72% along the *a*-axis and 3.42% along the *b*-axis. Due to the larger size of these crystallographic orientations, only three atomic layers of Ta and nine layers of $Al_2O_3$ were included in each slab. Both slabs were fully relaxed before interface construction. The α-Ta(110)/$Al_2O_3(11\bar{2}0)$ interface is labeled as model M, containing 108 Al, 162 O, and 135 Ta atoms, it was then built with a vacuum region of approximately 13 Å to avoid interactions between periodic images. The Brillouin zone sampling was performed with a 4 × 1 × 1 *k*-point grid, and geometric optimization was converged until energy differences fell below $1.0 \times 10^{-5}$ eV.

### *3. Interface formation energy*

The interface formation energy formalism was implemented to determine the thermodynamic stability of all treated α-Ta/$Al_2O_3$ interfaces. It is defined as:

$$\Lambda^{f}_{Ta/Al_2O_3} = \frac{1}{A} \Delta E^{slab} + \Omega^{f}_{Ta} + \Omega^{f}_{Al_2O_3} \tag{1}$$

with $\Delta E^{slab} = E^{slab}_{Ta/Al_2O_3} - E^{slab}_{Ta} - E^{slab}_{Al_2O_3}$ and $E^{slab}_{Ta/Al_2O_3}$, $E^{slab}_{Ta}$, and $E^{slab}_{Al_2O_3}$ represent the total energies (in eV) of the interface and the isolated surfaces, respectively. $A$ is the area of the interface (in Å$^2$), $\Omega^{f}_{Ta}$ and $\Omega^{f}_{Al_2O_3}$ represent the surface formation energies of each compound. These are defined as:

$$\Omega_{Ta}^{f} = \frac{1}{2A}\left(E_{Ta}^{slab} - \eta_{Ta}\mu_{Ta}\right) \tag{2}$$

and

$$\Omega_{Al_2O_3}^{f} = \frac{1}{A}\left\{E_{Al_2O_3}^{slab} - \frac{1}{2}\left(\frac{1}{2}\eta_{Al} + \frac{1}{3}\eta_{O}\right)\mu_{Al_2O_3}^{bulk} - \frac{1}{2}\left(\frac{1}{2}\eta_{Al} - \frac{1}{3}\eta_{O}\right)\Delta\mu\right\} \tag{3}$$

where $\eta_i$ and $\mu_i$ are the number of atoms and the chemical potential of the *i*-th species, respectively.

## III. RESULTS

### A. Phase purity and out-of-plane orientation

Figure 1(a) and Figure 2(a) show symmetric θ–2θ scans of the two films from 2θ = 5° to 115°. The scan of the film on c-plane sapphire contains only the $Al_2O_3$ 0006 and 00012 reflections at 41.70° and 90.76°, which are within 0.05° of their calculated positions and confirm the alignment, and the α-Ta 222 reflection at 107.14°. The 111 reflection of bcc α-Ta is forbidden, so the (111) orientation is identified through 222. No α-Ta 110 reflection is detected near 38.4° even though it is the strongest reflection of randomly oriented α-Ta, which excludes the (110)-oriented grains that commonly coexist with (111) grains on c-plane sapphire [19,23] within the detection limit of the scan. The film on a-plane sapphire shows the $Al_2O_3$ $11\bar{2}0$ and $22\bar{4}0$ reflections at 37.68° and 80.61° and the α-Ta 110 and 220 reflections at 38.22° and 81.92°, and no other film reflections. Neither film shows reflections of β-Ta, including the β-Ta 002 and 004 reflections near 33.7° and 71.0° that dominate textured β-Ta on c-plane sapphire [23] and the weak β-Ta 313 reflection near 58–60° detected in thicker unannealed (111) films grown with the same recipe [21].

The 222 reflection of the (111) film corresponds to $d_{222}$ = 0.9574 Å and an out-of-plane lattice parameter $a\perp$ = 3.317 Å, and the RSM of Figure 3(b) gives 3.318 Å. The 110 and 220 reflections of the (110) film give $a\perp$ = 3.328 and 3.324 Å; referencing the film peaks to the substrate reflections, which lie 0.08–0.10° below their calculated positions in this scan, gives 3.319–3.321 Å, and the RSM of Figure 4(b) gives 3.324 Å. Both films are therefore expanded normal to the surface relative to the room-temperature lattice parameter of bulk α-Ta, $a_0$ = 3.3058 Å at 25 °C, by 0.3–0.4% for (111) and 0.4–0.7% for (110).

### B. α-Ta(111) on c-plane sapphire

The asymmetric scan of Figure 1(c) places the α-Ta 321 reflection at 2θ = 120.77°, corresponding to $d_{321}$ = 0.8860 Å and a cubic lattice parameter of 3.315 Å, equal to $a\perp$ within 0.05%. Because the 321 plane normal lies only 22.2° from the film normal, this reflection weights the out-of-plane strain by $\cos^2(22.2°) = 0.86$ and the in-plane strain by 0.14, so its agreement with $a\perp$ establishes that the film is cubic to within about 0.3% in the in-plane direction. The rocking curve of the 222 reflection, Figure 1(d) has a FWHM of 0.278°. The θ–2θ widths of 0.2–0.24° reported for unannealed sputtered α-Ta(111) convolve crystallite size, microstrain, and instrumental broadening and do not measure tilt [20,21], and rocking curves of α-Ta(111) have, to our knowledge, not been reported, so the present value provides the first reference for the tilt mosaic of annealed (111) films.

The pole figure of the (111) film [Figure 3(a)] combines the $\alpha$-Ta {222} reflections with the $Al_2O_3$ {024} reflections recorded on the same sample. The $\alpha$-Ta reflections give four poles: the specular 222 pole at the center ($\alpha = 90°$, $\psi = 0°$) and three inclined poles at $\alpha = 19.5°$, separated by 120° in azimuth, which places the inclined poles at $\psi = 90° - \alpha = 70.5°$ from the surface normal. These are the positions required for a single (111)-oriented bcc variant, whose inclined {222} poles lie along the in-plane $\langle 11\bar{2} \rangle$ directions at the 70.53° angle between $\langle 111 \rangle$ directions. The 180° rotation twin about [111] shares the first-layer hexagonal net of the parent and differs only in the stacking of the deeper Ta layers relative to the threefold sapphire surface, so its inclined {222} poles would form a second triad at the same $\alpha$, rotated by 60° in azimuth. These positions lie at the azimuths of the substrate poles but closer to the rim of the pole figure ($\alpha = 19.5°$ rather than 32.4°), and no $\alpha$-Ta intensity appears there, which establishes a single, untwinned variant over the irradiated area within the detection limit of the measurement. This result extends the single-orientation pole figure reported for sputtered $\alpha$-Ta(111) without post-growth annealing [10] to a film whose tilt mosaic and lattice parameters are also quantified.

The substrate contributes three $Al_2O_3$ {024} poles at $\alpha = 32.4°$ ($\psi = 57.6°$), the second-order reflections of the upper-hemisphere r-plane normals, which lie along three of the six in-plane $\langle 10\bar{1}0 \rangle$ directions. The $\alpha$-Ta {222} triad is rotated by 60° from the substrate triad, so the inclined $\alpha$-Ta poles, which lie along $\alpha$-Ta$\langle 11\bar{2} \rangle$, point along the remaining three $\langle 10\bar{1}0 \rangle$ directions. This establishes the in-plane relationship $\alpha$-Ta$\langle 11\bar{2} \rangle \| Al_2O_3 \langle 10\bar{1}0 \rangle$, equivalently $\alpha$-Ta$\langle 1\bar{1}0 \rangle \| Al_2O_3 \langle 11\bar{2}0 \rangle$, which matches the hexagonal $\alpha$-Ta(111) net ($\sqrt{2}a_0 = 4.675$ Å) to the sapphire surface lattice ($a = 4.759$ Å) with a 1.8% mismatch and agrees with the relationship reported for sputtered $\alpha$-Ta(111) and Nb(111) on c-plane sapphire [10]. The relationship has also been reported as $\alpha$-Ta$[1\bar{1}0] \| Al_2O_3 [10\bar{1}0]$ and stated to be equivalent to $\alpha$-Ta$(\bar{1}10) \| Al_2O_3 (2\bar{1}\bar{1}0)$ [20]; the plane form agrees with the present result, whereas the direction form would rotate the $\alpha$-Ta {222} triad by 30° from the substrate triad. The 30° difference between the two forms is the same kind of basal-plane indexing discrepancy identified for Nb on sapphire [40]. The 60° rotation further fixes the twin sense of the film relative to the substrate. The upper-hemisphere sapphire $\{10\bar{1}4\}$ poles ($\psi = 38.2°$) occupy the same azimuths as the inclined $\alpha$-Ta {222} poles, and the $\alpha$-Ta {110} poles ($\psi = 35.3°$) share those azimuths, so the variant that grows is the one whose {110} planes lie within 3.0° of the sapphire $\{10\bar{1}4\}$ planes, whereas its twin would place its {110} poles along the r-plane normals.

The RSM of Figure 3(b) shows the $\alpha$-Ta 222 reflection elongated along $Q_x$, with a transverse extent corresponding to an angular width of about 0.3° that matches the rocking curve, and with its maximum displaced in $Q_x$ from the $Al_2O_3$ 00012 reflection by about 0.03 $nm^{-1}$, which corresponds to a tilt of approximately 0.2° between the $\alpha$-Ta [111] axis and the sapphire c axis. A tilt of this magnitude does not alter the single-variant character of the film but is relevant to the interpretation of the mosaic and is discussed in Sec. IV C.

## C. $\alpha$-Ta(110) on a-plane sapphire

The asymmetric scan of Figure 2(c), recorded with the $\alpha$-Ta 121 reflection in the diffraction condition, also contains the $Al_2O_3$ $30\bar{3}0$ reflection at 68.14°. This coincidence is itself diagnostic.

The α-Ta 121 normal is inclined by 30.0° from [110], and the $Al_2O_3$ $30\bar{3}0$ normal is inclined by 30.0° from $[11\bar{2}0]$, so both reflections satisfy the Bragg condition at the same tilt; they can also share the same azimuth only if the in-plane projection of α-Ta[121], which is α-Ta$[\bar{1}12]$, is parallel to that of $Al_2O_3[30\bar{3}0]$, which is the sapphire m direction normal to the c axis. Since α-Ta$[\bar{1}12]$ is perpendicular to α-Ta$[1\bar{1}1]$ within the (110) plane, the asymmetric scan places a ⟨111⟩ direction of the film along $Al_2O_3[0001]$ and fixes the three-dimensional registry α-Ta(110)$\parallel Al_2O_3(11\bar{2}0)$ with α-Ta⟨111⟩$\parallel Al_2O_3[0001]$, which excludes registries in which another low-index direction of the film lies along the sapphire c axis. We label the observed variant α-Ta$[1\bar{1}1]\parallel Al_2O_3[0001]$. This is the registry first established for Nb on sapphire [40,41] and inferred for sputtered α-Ta(110) on a-plane sapphire from interfacial geometry [17], and it is the registry of the DFT model M. The registry admits two variants, with α-Ta$[1\bar{1}1]$ or α-Ta$[\bar{1}11]$ along $Al_2O_3[0001]$, each of which places a {121} pole at the azimuth of $Al_2O_3$ $30\bar{3}0$; the asymmetric scan therefore cannot distinguish them, and the pole figure below is required to count them. The α-Ta 121 reflection lies at $2\theta = 69.43°$, corresponding to $d_{121} = 1.3526$ Å. Because the 121 normal weights the in-plane strain along α-Ta$[\bar{1}12]$ by $\sin^2(30°) = 0.25$, combining $d_{121}$ with $a\perp$ yields the in-plane strain along this direction; the values above imply an in-plane parameter smaller than $a\perp$, consistent with in-plane compression and Poisson expansion along the normal, but the magnitude is sensitive to the 0.07–0.10° alignment offsets. and should be determined from an asymmetric RSM.

The pole figure of Figure 4(a), recorded at the Bragg angles of α-Ta 200 and $Al_2O_3$ $30\bar{3}0$, contains two α-Ta poles at $\alpha = 45°$ separated by 180° in azimuth and two substrate poles at $\alpha = 60°$, also separated by 180°. These tilts correspond to $\psi = 90° - \alpha = 45°$ and 30° from the surface normal. For a single (110) variant, the {200} poles (100) and (010) both lie at $\psi = 45°$ along the in-plane α-Ta$[1\bar{1}0]$ direction and its reverse, and the substrate $\{30\bar{3}0\}$ poles lie at $\psi = 30°$ along the in-plane m direction. Under the registry fixed above, α-Ta$[1\bar{1}0]$ lies 35.3° from $Al_2O_3[0001]$ and therefore 54.7° from the m direction, which agrees with the measured offset of $52° \pm 2°$ between the α-Ta and substrate poles. The weak alternative variant, with α-Ta$[\bar{1}11]\parallel Al_2O_3[0001]$, is related to the observed one by a 70.5° rotation about [110] and, being its mirror image across the sapphire c axis, would place a second pair of {200} poles at the same $\alpha$ and the same 54.7° offset on the other side of the m direction, rotated by 70.5° from the observed pair. No intensity appears at these positions. This distinguishes the present film from sputtered α-Ta(110) grown at 700 °C without annealing, in which $\varphi$ scans resolved both variants with one dominant [8], and from the twin-symmetry texture reported for energetically condensed Nb(110) on a-plane sapphire [42], and it reproduces the single-variant result obtained for MBE-grown α-Ta(110) [16] in a sputtered film.

The rocking curve of the 110 reflection [Figure 2(d)] is not a single peak. It consists of a sharp component with a FWHM of 0.057° as measured, a weaker satellite displaced by $\Delta\omega \approx +0.08°$ at about one fifth of the peak intensity and a broad diffuse base that extends over more than 1° and carries a substantial fraction of the integrated intensity. The ratio of the integrated intensities of the coherent and diffuse components is 1.64, so the diffuse base carries 38% of the intensity diffracted by the film. The main peak is 2.4–3.4 times wider than the narrowest rocking curves reported for sputtered α-Ta(110) on a-plane sapphire (0.017–0.024° for 30 nm films, which contain two variants [8] and approaches the widths of single-crystal W(110) films on a-plane sapphire (0.02–0.04° for 10–100 nm films [43]. The origin of the two-component line shape is discussed in Sec. IV C. The RSM of Figure 4(b) shows the $\alpha$-Ta 110 and $Al_2O_3$ $11\bar{2}0$ reflections at the same $Q_x$, so the (110) planes of film and substrate are parallel within the resolution of the map, and the film reflection is elongated along $Q_z$ by an extent consistent with a coherent thickness comparable to the 46.6 nm XRR thickness. Thickness (Laue) fringes accompany the $\alpha$-Ta 220 reflection [Figure 2(b)], most clearly on its low-angle side. Their presence indicates that crystalline coherence extends through essentially the full film thickness with a uniform thickness over the irradiated area. Comparable fringes are absent around the 222 reflection of the (111) film, consistent with its larger tilt mosaic and with the greater substrate and surface roughness obtained from XRR (Sec. III D).

## D. X-ray reflectivity

Figure 5 shows the XRR spectra and three-layer fits. For the (111) film, the fit gives a surface oxide of $1.46 \pm 0.19$ nm thick with a density $5.09 \pm 0.4$ g $cm^{-3}$), followed by a Ta layer of $56.85 \pm 0.15$ nm with density $12.23 \pm 0.2$ g $cm^{-3}$), and an interfacial layer of $2.05 \pm 0.2$ nm with density $8.34 \pm 0.2$ g $cm^{-3}$ with corresponding roughnesses of 1.49, 1.39, and 0.58 nm and a substrate roughness of 1.74 nm. For the (110) film, the corresponding values are $1.909 \pm 0.01$ nm ($5.54 \pm 0.03$ g $cm^{-3}$), $46.63 \pm 0.06$ nm ($12.03 \pm 0.16$ g $cm^{-3}$), and $1.940 \pm 0.02$ nm ($10.93 \pm 0.14$ g $cm^{-3}$), with roughnesses of 0.28, 0.41, and 0.58 nm and a substrate roughness of 0.56 nm. The Kiessig fringes of the (110) film persist to beyond $2\theta = 4°$, whereas those of the (111) film are damped by $2\theta \approx 3°$, in agreement with the smaller fitted roughnesses of the (110) film and with the presence and absence of Laue fringes in XRD.

The Ta-layer densities of 12.0–12.2 g $cm^{-3}$ are 27% below the bulk density of $\alpha$-Ta (16.6 g $cm^{-3}$), the same deficit found in unannealed (111) films grown with the same recipe [21]. The interfacial layers are 1.9–2.1 nm thick in both films. The density of the (111) interfacial layer is close to that of $Ta_2O_5$ (8.2 g $cm^{-3}$) [21], whereas that of the (110) interfacial layer lies between those of $Ta_2O_5$ and Ta. Because XRR measures only the laterally averaged electron density, these layers are described here as interfacial layers of intermediate electron density rather than assigned a chemical identity; their relation to the DFT results and to prior interface studies is discussed in Sec. IV D.

## E. Surface morphology

Figure 6 shows AFM topographs of both films. The (111) surface [Figure 6(a,b)] is smooth, with most features within 1–2 nm of the mean surface height, while the (110) surface [Figure 6(d,e)] shows comparable height variation together with well-defined atomic terraces. Both 5 μm × 5 μm scans also contain sparse islands 10–16 nm high. Those on the (110) film are elongated and share a common long axis, which is the morphological counterpart of a single in-plane variant; on c-plane sapphire, by contrast, $\alpha$-Ta(110) grains elongate along three directions separated by 60° [23]. The composition and structure of the islands are not determined by the present measurements; their small area fraction places them below the volume sensitivity of the diffraction measurements, so XRD alone cannot establish that they share the orientation of the film.

Line profiles across the terraces [Figure 6 (c,f)] give step heights of 0.23 ± 0.02, 0.24 ± 0.02, and 0.24 ± 0.01 nm on the (110) film, equal within uncertainty to the (110) interplanar spacing of 0.234 nm, so the (110) surface terminates in monolayer steps. The terraces between these steps are about 140–250 nm wide, which for monolayer steps corresponds to a local vicinal angle of 0.05–0.1°. The (111) film shows steps of 0.67 ± 0.03 and 0.69 ± 0.03 nm. These heights correspond to seven (222) interplanar spacings ($7d_{222} = 0.669$ nm) within uncertainty, rather than to a single step of the threefold (111) stacking period ($a_0\sqrt{3}/2 = 0.286$ nm), and therefore indicate bunched steps.

## F. First-principles interface structure and energetics

### *(111) Ta on c-plane Sapphire Simulations:*

All interfacial models were constructed by depositing the α-Ta(111) film on top of the $Al_2O_3$ (0001) surface, using two substrate configurations: one with a regular atomic arrangement and another with a single aluminum atom removed from the surface. For each substrate, three distinct atomic configurations were explored for the epitaxial growth of α-Ta, resulting in a total of six systems.

Figure 7(a–c) shows the three stacking configurations considered for the growth, while Figure 7(d) illustrates all six interfacial models, highlighting the differences in atomic arrangement depending on the stacking and substrate configuration. These models correspond to the fully relaxed structures.

The six models are labeled as $M_1$, $M_{1\text{-Va}}$, $M_2$, $M_{2\text{-Va}}$, $M_3$, and $M_{3\text{-Va}}$, where $M_1$ to $M_3$ correspond to the three stacking configurations, and the suffix ‘Va’ indicates the presence of an aluminum vacancy in the substrate.

After structural relaxation of the interfacial models, five of the configurations maintain their initial geometry, preserving the relative arrangement between the tantalum film and the substrate surface. However, model $M_2$ exhibits distinct behavior: during the relaxation process, its structure spontaneously evolves into a geometry equivalent to that of model $M_1$. This shift suggests that specific atomic interactions between the Ta layers and the $Al_2O_3$ surface sites promote a particular alignment, possibly related to the local coincidence of atomic positions at the interface. The reconfiguration of $M_2$ toward $M_1$ implies that the original placement in $M_2$ fails to remain stable within the geometric constraints imposed by the substrate, likely due to local mismatches in atomic packing or lateral forces driving the film toward a more favorable interfacial position. Overall, the α-Ta(111) film appears to grow coherently on the substrate, showing epitaxial continuity without significant rotation or misalignment.

### *(110) Ta on a-plane Sapphire Simulations:*

Figure 8 shows the configurations considered for the growth of the α-Ta(110) on top of the $Al_2O_3(11\bar{2}0)$. After structural relaxation of the interface model, small atomic displacement is observed within the α-Ta(110) film, however, the overall atomic arrangement remains largely preserved, with no abrupt structural changes. This behavior indicates that epitaxial growth occurs, as the Ta layers maintain coherence with the underlying $Al_2O_3(11\overline{2}0)$ substrate. Figure 8(a) shows the top view of the interface, highlighting the ordered surface arrangement, while Figure 8(b) presents the side view, confirming the structural continuity across the interface.

### *Thermodynamic Stability*

A 3D representation in Figure 9 shows the interface formation energy as a function of the chemical potential variations of Ta and Al. Each plane represents a different interface model. For tantalum, the chemical potential ranges from Ta-rich conditions ($\mu_{Ta} = \mu_{Ta}^{bulk}$) to Ta-poor conditions, defined as ($\mu_{Ta} = \mu_{Ta}^{bulk} - E_{coh}^{Ta}$), where $E_{coh}^{Ta}$ is the cohesive energy of tantalum. For $Al_2O_3$, the chemical potentials of Al and O are coupled via the stoichiometry of the compound, expressed as $2\mu_{Al} + 3\mu_{O} = \mu_{Al_2O_3}^{bulk}$. Under Al-rich conditions, $\mu_{Al}$ approaches $\mu_{Al}^{bulk}$, which implies O-poor conditions. Conversely, Al-poor conditions correspond to O-rich conditions, where $\mu_{O}$ increases toward its upper bound set by $O_2$ gas equilibrium.

This representation allows visualization of how the interfacial formation energy varies under different chemical conditions relevant to epitaxial growth. However, in Figure 10, 2D plots are presented to better visualize the evaluated chemical conditions. These plots represent the same behavior shown in Figure 9, but projected onto 2D views along their respective axes. This facilitates a clearer comparison between the different interfacial models and allows for a more direct identification of the most stable configurations under each set of chemical potentials.

For every model, Ta-rich conditions yield the lowest interfacial formation energy, indicating that a chemically Ta-rich environment promotes greater structural stability at the α-Ta/$Al_2O_3$ interface. This behavior suggests enhanced interfacial compatibility due to reduced structural mismatch and optimal atomic coordination between the tantalum layers and the substrate under these chemical conditions. Models $M_{1|2}$ and $M_3$ present very similar formation energies across all evaluated conditions. This close energetic similarity indicates that both atomic configurations are structurally equivalent or nearly so, providing comparable interfacial stability regardless of the specific chemical environment. These results therefore demonstrate that, among the (111) models, model $M_{1|2}$ consistently exhibits the lowest interface formation energies under Al-rich conditions, confirming its structural compatibility with the substrate in such chemical environments.

Furthermore, for models containing an aluminum surface vacancy, the lowest formation energies are found under Al-poor conditions. This indicates that the presence of an aluminum vacancy reduces structural tension under O-rich conditions, preferentially stabilizing these configurations. This result demonstrates that under Ta-rich conditions, the vacancy-containing interface models exhibit the lowest formation energies, indicating that tantalum growth effectively stabilizes the system by compensating for the structural effects of the aluminum vacancy and reducing the overall system energy. Additionally, under Ta-poor conditions model M has the lowest interfacial formation energy of all the models. However, it displays a distinct energetic behavior compared to the other systems, as shown in Figure 10, where lower formation energies are observed across variations in the chemical potentials.

The phase diagram in Figure 11 illustrates the relative thermodynamic stability regions for the interfacial models $M_{2\text{-}Va}$, $M_{1|2}$, and M as a function of the chemical potential variations $\Delta\mu_{Ta}$ and $\Delta\mu$.

Among the (111) models, the $M_{2\text{-}Va}$ model exhibits the lowest interfacial formation energy, covering both Ta-poor and Ta-rich environments, as well as Al-poor and a large portion of Al-rich conditions. However, as the system approaches extreme Al-rich conditions, the $M_{1|2}$ model becomes the most stable, exhibiting the lowest interfacial formation energy in this narrow chemical window. When model M is included, as in the phase diagram, it dominates the stability region (dark red) under all but Ta-rich conditions as the chemical potential of Al varies from poor to rich. This model maintains lower interfacial formation energies across nearly all evaluated chemical environments, except near Ta-rich conditions, where the $M_{2\text{-}Va}$ configuration (orange) and, at the Al-rich extreme, the $M_{1|2}$ configuration (purple) are lower in energy.

### *Electron Localization Function*

Figure 12 presents the results of the Electron Localization Function (ELF) analysis performed at the $\alpha$-Ta/$Al_2O_3$ interface, specifically for systems $M_{1|2}$ (Figure 12(a)) and $M_{2\text{-}Va}$ (Figure 12(b)). This analysis aims to characterize the type and nature of chemical bonds formed between Ta atoms and the nearest oxygen atoms at the interface. In both cases, the ELF plots clearly show two well-defined maxima: the first one associated with the Ta atoms, and the second corresponding to the oxygen atoms. These maxima reflect regions of high electron localization around the atomic nuclei.

In Figure 12(a), an interaction between one Ta atom and three surrounding oxygen atoms is represented by the curves Ta–O(1–3). These curves exhibit an interatomic Ta–O distance of ~2.3 Å and show ELF values around 0.15 between the two maxima. Such low electron localization values indicate a predominantly ionic character of the bonding interaction, suggesting limited electron sharing between Ta and O atoms. In contrast, Figure 12(b) shows interactions involving two distinct Ta atoms, each coordinated with three oxygen atoms, resulting in six ELF curves. Curves Ta–O(1–3), corresponding to the first Ta atom, have shorter bond distances (~2.0 Å) and higher ELF values (~ 0.32), indicative of more covalent interactions with significant electron sharing. Conversely, curves Ta–O(4–6), related to the second Ta atom, present larger interatomic distances (~2.3 Å) and lower ELF values (~ 0.15), resembling the predominantly ionic character observed in system $M_{1|2}$. These differences in electron localization clearly demonstrate that the presence of an aluminum vacancy at the surface introduces substantial heterogeneity in local chemical interactions at the interface, simultaneously generating regions of stronger, shorter covalent bonds along with regions characterized by weaker, longer ionic interactions.

### *Oxygen diffusion*

A detailed study was carried out with the objective of evaluating the possibility of oxygen atom diffusion from the substrate into the upper layers of Ta at the $\alpha$-Ta/$Al_2O_3$ interface. To investigate this phenomenon, a total of eight independent simulations were performed: four on the $M_{1|2}$ system and four on the $M_{2\text{-}Va}$ system. In each set, three simulations consisted of displacing the oxygen atoms closest to the interface vertically along the [0001] direction, increasing their original position by 1.5 Å. Subsequently, a full structural relaxation was performed for each system, allowing the atoms to move freely until reaching energetically stable configurations. In these simulations, it was consistently observed that the oxygen atoms spontaneously returned to their original positions near the interface, thus recovering the initial configuration prior to displacement. Next, one oxygen atom from the substrate was extracted and inserted between the top three atomic layers of tantalum, thereby simulating a hypothetical diffusion process into the metallic region. Once again, the system was fully relaxed until the minimum energy configuration was obtained. The results of the structural relaxation performed for the systems with oxygen inserted into the top Ta layers are shown in Figure 13. Panel (a) illustrates the relaxed configuration of the $M_{1|2}$ system, while panel (b) corresponds to the $M_{2\text{-}Va}$ system, both containing one oxygen atom inserted into the Ta film. These structures represent the final atomic configurations after full relaxation, reflecting the system’s response to hypothetical oxygen diffusion into the metal. The total energies of these modified configurations were then compared to those of the original, unmodified interface systems. It was found that the systems with inserted oxygen are energetically unfavorable, with energy differences of 2.7 eV for $M_{1|2}$ and 1.5 eV for $M_{2\text{-}Va}$.

The results clearly show that the configurations with oxygen incorporated into the superficial Ta layers exhibit significantly higher energy than the original interfacial system. This notable increase in energy implies a substantial loss of structural stability, revealing that such a configuration is not energetically favorable. This energy difference provides strong evidence that the oxygen atoms in the substrate occupy highly stable interfacial positions and remain strongly bonded to the $Al_2O_3$. Therefore, it is concluded that spontaneous diffusion of oxygen from the substrate into the Ta layers is not energetically favorable at this interface. This finding is particularly relevant for practical applications, especially in the fabrication of devices where long-term chemical and structural stability is required at metal–oxide interfaces.

## IV. DISCUSSION

### A. Establishing single-variant character

A film qualifies as a single crystal in the sense relevant here when one out-of-plane orientation, one in-plane variant, and a narrow tilt distribution are established over a macroscopic area. The present measurements satisfy these criteria with quantified sensitivity. Symmetric scans exclude other out-of-plane orientations and β-Ta; the pole figures exclude the specific variants that sapphire symmetry permits for each orientation, namely the 180° rotation twin of α-Ta(111) on c-plane sapphire and the 70.5° variant of α-Ta(110) on a-plane sapphire, and together with the substrate poles recorded on the same samples they fix the in-plane relationships and the twin sense of the (111) film; the asymmetric scans and RSMs establish the cubic lattice parameters and the alignment of film and substrate; and the rocking curves quantify the tilt mosaic. Electron microscopy, by contrast, samples regions micrometers across, and its demonstration of local registry [9,20] does not by itself exclude variants that occupy a minority of the film. The comparison with Nb(110) on a-plane sapphire is instructive in this respect, since twin-symmetry grains were detected by X-ray pole figures, which sample the full film thickness, while electron backscatter diffraction of the topmost ~50 nm detected only one orientation [42].

## B. Variant selection by the symmetry of the substrate

The variants that must be excluded follow from the three-dimensional registry of bcc metals on sapphire, in which the bcc $\langle 110 \rangle$ rows are parallel to the sapphire $\langle 11\bar{2}0 \rangle$ directions and a bcc $\langle 111 \rangle$ axis is parallel to the sapphire c axis [31,41]. On the a-plane, this registry admits two (110) variants, with $\alpha$-Ta$[1\bar{1}1]$ or $\alpha$-Ta$[\bar{1}11]$ along $Al_2O_3[0001]$, which are related by the 70.5° rotation about [110] observed in sputtered $\alpha$-Ta(110) [8]. The two variants would be equivalent if the sapphire c axis were a sixfold axis; it is not, because the ordering of Al cations and vacancies reduces the symmetry about [0001] to threefold, which makes the two registries energetically distinct and accounts for the dominance of one variant in films that contain both [40]. On the c-plane, the (111) twin shares the first-layer net with the parent and differs only in the stacking of deeper layers relative to the threefold substrate, so the energy that discriminates the twin from the parent is transmitted through the interfacial bonding examined by the DFT calculations. The pole figure of Figure 3(a) identifies which stacking is selected: the variant that grows places its {110} planes within 3.0° of the sapphire $\{10\bar{1}4\}$ planes, whereas the twin would place its {110} poles at the azimuths of the r-plane normals. Whether any of the DFT placement configurations corresponds to the twin of another has not been established, so the present calculations do not yet discriminate between the observed variant and its twin; computing the twin-related stacking on the lowest-energy termination would test whether interface energy alone accounts for the observed selection. A minority variant that is energetically disfavored but kinetically nucleated is the expected outcome of growth at moderate temperature, and its elimination requires boundary migration. The 1000 °C anneal ($T_h = 0.39$) lies above the range of homologous temperatures at which grain-boundary migration becomes increasingly important in sputtered films [44], and grain growth in thin films is known to select orientations that minimize the sum of surface, interface, and strain energies [45]. The observation that only the films annealed for 15 and 25 h were single-variant is consistent with anneal-driven consumption of the disfavored variant.

## C. Mosaic structure and the two-component rocking curve

The rocking curve of the (110) film has the line shape that characterizes semicoherent bcc films on sapphire. In high-resolution scattering from Nb(110) on sapphire, reflections from planes parallel to the surface consist of a resolution-limited peak superimposed on a broader diffuse component with a Lorentzian-squared profile, whereas in-plane reflections show only the broad component, and the lattice mismatch is relieved by domains rotated randomly in the film plane [46,47]. A general treatment attributes the coexistence of a narrow peak and diffuse scattering to a finite correlation length of the rotational disorder generated by mismatch, with the film–substrate adhesion controlling the anisotropy of the line shape [48], and diffraction theory for randomly distributed misfit dislocations separates a coherent peak from a diffuse component at low dislocation densities [49]. The same two-component shape has been reported for Nb(110) [31,50] and W(110) [43] on a-plane sapphire, where the narrow component reflects flat lattice planes that remain registered to the substrate over long lateral distances and the broad component reflects local strain from interfacial misfit dislocations, which have been characterized at $(110)Nb \parallel (11\bar{2}0)$ sapphire interfaces [51]. In this framework, the 0.057° component of the (110) film measures the long-range registry of the film to the substrate rather than the full tilt distribution, and the ratio of coherent to diffuse intensity 1.64 here, is the quantity that reflects the density of interfacial defects.

The satellite at $\Delta\omega \approx +0.08°$ originates in the substrate. The rocking curve of the $Al_2O_3$ $11\overline{2}0$ reflection recorded under the same conditions contains a satellite at $\pm 0.08°$, so the satellite in the $\alpha$-Ta 110 rocking curve records a region of the substrate whose $(11\overline{2}0)$ planes are tilted by about 0.08° relative to the main crystal, which the film replicates through epitaxy. Bulk sapphire crystals can contain low-angle grain boundaries that separate slightly misoriented subgrains [52]. Because a rocking curve measures the tilt of the diffracting planes, the satellite identifies a tilted subgrain rather than a substrate region rotated about the surface normal, which would instead add a second pair of $Al_2O_3$ $\{30\overline{3}0\}$ poles at $\alpha = 60°$ to the pole figure of Figure 4. The satellite therefore reflects substrate mosaic transmitted to the film rather than an additional in-plane variant of $\alpha$-Ta, which is why it is excluded from the coherent-to-diffuse intensity ratio.

The (111) film has a tilt mosaic about five times broader than the coherent component of the (110) film, no resolved coherent component, no Laue fringes, and greater substrate and surface roughness. The two interfaces relieve mismatch differently. The (111) interface has the smaller mismatch (1.8%) but couples a threefold film net to a threefold substrate, so the stacking of the film is set by interfacial registry, whereas the (110) interface carries a larger and anisotropic mismatch (3.4–3.7% in the DFT supercell) that, by analogy with Nb(110) on a-plane sapphire, is relieved by a misfit-dislocation network leaving the film planes registered over long distances [31,51]. Why the smaller mismatch yields the broader mosaic is not resolved by the present data; the roughness of the sapphire surface fitted for the (111) sample (1.74 nm, compared with 0.56 nm for the a-plane substrate) suggests that substrate morphology contributes. The tilt of about 0.2° between the $\alpha$-Ta [111] axis and the sapphire c axis indicated by the RSM could arise from substrate miscut or from interfacial dislocations, and RSMs recorded at azimuths 180° apart and referenced to the miscut direction of the substrate would distinguish these.

The out-of-plane expansion of both films (0.3–0.4% for (111) and 0.4–0.7% for (110)) indicates residual in-plane compression, which for the (110) film is supported by the asymmetric 121 reflection. Residual biaxial strain from differential thermal contraction between Ta and sapphire on cooling from 1000 °C [53–55] and interstitial species retained in the lattice [56] are candidate contributions.

## D. Oxygen, orientation selection, and the interface

The growth phase map identifies oxygen supply as the variable that selects $\alpha$-Ta(111) over $\alpha$-Ta(110) on c-plane sapphire, with the (111) orientation dominating at $2\Phi O_2/\Phi_{Ta} = 2.2 \times 10^{-4}$ from 300 to 700 °C and (110) dominating under the UHV baseline ($2\Phi O_2/\Phi_{Ta} \leq 4.8 \times 10^{-6}$) at every temperature [23]. The (111) orientation of the present c-plane film, grown at 650 °C with oxygen-bearing species below $1 \times 10^{-9}$ Torr ($2\Phi_{O_2}/\Phi_{Ta} \leq 4.4 \times 10^{-5}$ at 2.94 nm $s^{-1}$), lies between these two conditions. A difference in substrate preparation could supply the oxygen that favors (111). The substrates here were annealed at 1200 °C for 1–2 h, without the 24 h anneal and in situ ultraviolet illumination used to desorb water in the growth-map study, which may leave more hydroxyl or adsorbed oxygen on the sapphire surface. The growth map also showed that, at the trace-oxygen condition, the sapphire receives about 4.5 times more oxygen during the pre-deposition exposure than the growing film receives during deposition, so the oxygen state of the substrate surface at nucleation can outweigh the oxygen supplied during growth [23]. These observations, together with the dependence of orientation on base pressure in earlier sputtered films [19] and the switch from (111) to six-domain (110) growth on plasma-damaged sapphire [10], point to the oxygen state of the sapphire surface at nucleation as the controlling variable, in agreement with the DFT conclusion that the oxygen content of the sapphire surface before deposition sets the Ta/sapphire interface structure [9].

Oxygen also bears on the phase purity and on the interfacial layer. Substantial β-Ta formed in the growth map only at $2\Phi_{O_2}/\Phi_{Ta} = 19$, more than five orders of magnitude above the upper bound for the present growth, and was absent at 900 °C at every oxygen dose [23]; incorporated oxygen is also known to raise the temperature of the β→α transformation [57]. The absence of β-Ta in both films is therefore expected from the low oxygen supply during growth, and any β-Ta nucleated at the interface would be exposed during the 1000 °C anneal to temperatures above those at which the growth map detected no β-Ta. During the anneal, oxygen dissolved in the film is fully mobile: extrapolating the activation energy (1.10 eV) and prefactor ($2.03 \times 10^{-5}$ $cm^2$ $s^{-1}$) for interstitial oxygen diffusion in Ta [58] gives a lattice diffusion length $\sqrt{(Dt)}$ of 70 and 90 μm for 15 and 25 h at 1000 °C, more than three orders of magnitude larger than the film thickness. Concentration gradients established during growth therefore cannot survive the anneal, and dissolved oxygen can redistribute to the surface and the interface. This redistribution offers one explanation for interfacial layers of reduced electron density that are thicker (1.9–2.1 nm) than the 0.88 nm pseudomorphic layer of unannealed films [21] and the 0.65 nm intermixed layer reported elsewhere [9]. The DFT result that substrate oxygen does not migrate into the Ta film constrains this picture, since any oxygen-enriched interfacial layer must then derive from oxygen present at the surface before growth or from the gas phase rather than from decomposition of the sapphire. The XRR layer could alternatively represent a structural rather than chemical modification, such as the strained region surrounding a misfit-dislocation network, which also lowers the average electron density relative to the bulk film; sharp interfaces without intermixing have been resolved by electron microscopy in high-temperature (110) films [18] and in sputtered (111) films [10].

## E. Implications for superconducting devices

Interfacial crystallography has emerged as a candidate source of loss in epitaxial Ta on sapphire, with direct α-Ta(111)/$Al_2O_3$(0001) interfaces associated with internal quality factors near $8 \times 10^3$ and the microscopic mechanism left open [10]. Distinguishing among proposed mechanisms requires films in which the interface is the only structural variable. Single-variant films remove variant and grain boundaries from the comparison, and producing them in two orientations with one process allows the (111)/(0001) and (110)/$(11\overline{2}0)$ interfaces to be compared while holding the deposition chemistry fixed. The two interfaces differ in symmetry, in mismatch, and in the mode of strain relief evident in the rocking curves, and the DFT calculations specify their bonding and their stability against oxygen migration. Resonator measurements on films of the type reported here would therefore test whether the excess loss of epitaxial Ta on sapphire tracks the interfacial registry, the misfit-dislocation density measured by the diffuse rocking-curve component, or the interfacial layer resolved by XRR.

## V. CONCLUSIONS

α-Ta films grown by DC magnetron sputter epitaxy at 650 °C and annealed in situ at 1000 °C form single-variant crystals of α-Ta(111) on c-plane sapphire and α-Ta(110) on a-plane sapphire. Symmetric diffraction excludes β-Ta and competing α-Ta orientations, and pole figures referenced to substrate reflections recorded on the same samples resolve the in-plane structure of each film. In the (111) film, a single {222} triad rotated by 60° from the $Al_2O_3$ {024} triad excludes the rotation twin and fixes the in-plane relationship $\alpha\text{-Ta}\langle 1\bar{1}0\rangle \parallel Al_2O_3\langle 11\bar{2}0\rangle$ together with the twin sense of the film, which excludes one of the two relationships reported for sputtered α-Ta(111). In the (110) film, the coincidence of the α-Ta 121 and $Al_2O_3$ $30\bar{3}0$ reflections and the azimuthal offset of the {200} poles (52° ± 2°, close to the 54.7° required) fix the registry $\alpha\text{-Ta}(110) \parallel Al_2O_3(11\bar{2}0)$ with $\alpha\text{-Ta}\langle 111\rangle \parallel Al_2O_3[0001]$, and only one of the two variants permitted by this registry is present. The (111) film has a tilt mosaic of 0.278°, whereas the rocking curve of the (110) film resolves into a 0.057° coherent component carrying 62% of the diffracted intensity and a diffuse base characteristic of a semicoherent interface relieved by misfit dislocations, together with a satellite inherited from a tilted subgrain of the substrate. Both films are slightly expanded normal to the surface. XRR resolves a native oxide, the Ta layer, and an interfacial layer of intermediate electron density, and AFM resolves monolayer steps on the (110) surface and bunched steps on the (111) surface.

First-principles calculations establish the thermodynamics and bonding of both interfaces. For $\alpha\text{-Ta}(111)/Al_2O_3(0001)$, the interface energy depends on both the stacking of the Ta film and the termination of the substrate. The $M_2$ placement relaxes spontaneously into the $M_1$ geometry, Ta-rich conditions minimize the interface formation energy, and, among the (111) models, the Al-vacancy configuration $M_{2\text{-Va}}$ has the lowest formation energy over most of the accessible chemical-potential range, giving way to the vacancy-free $M_{1|2}$ configuration only under extreme Al-rich conditions. The $\alpha\text{-Ta}(110)/Al_2O_3(11\bar{2}0)$ interface (model M) retains its epitaxial alignment upon relaxation, and its formation energy depends more weakly on the Ta chemical potential than those of the (111) models. Interfacial Ta–O bonding is predominantly ionic on the vacancy-free termination, whereas an Al vacancy introduces shorter Ta–O bonds of partially covalent character. The energy cost of 2.7 and 1.5 eV for placing a substrate O atom in the Ta film shows that the migration of substrate oxygen into the metal is energetically unfavorable, so any oxygen enrichment of the interfacial layer resolved by XRR must originate from oxygen present at the substrate surface before growth or supplied from the gas phase rather than from decomposition of the sapphire. Combined with the oxygen-controlled orientation selection established in the companion growth map, these results define a sputter-epitaxy route to single-variant α-Ta in two orientations with structurally and chemically specified interfaces, providing the materials basis for isolating the contribution of interfacial crystallography to loss in superconducting circuits.

# ACKNOWLEDGMENTS

This material was based upon work supported by the National Science Foundation under Grant No. 2328747. Projects IA100226 and IG100227 of the DGAPA-UNAM for their partial financial support. The calculations were performed at the DGCTIC-UNAM Supercomputing Center as part of projects LANCAD-UNAM-DGTIC-368 and LANCAD-UNAM-DGTIC-422. We thank Aldo Rodríguez Guerrero for his technical support.

# AUTHOR DECLARATIONS

**Conflict of Interest.** The authors have no conflicts to disclose.

**Author Contributions.**

**Nate Price**: Writing-Original draft (lead); Data curation (lead); Formal Analysis (lead); Conceptualization (lead); Investigation (lead). **Jose Gutiérrez-Londoño:** Writing-Original draft (lead); Data curation (lead); Formal Analysis (lead); Conceptualization (lead); Investigation (lead). **Carlos A. Corona-García:** Data curation (support); Validation (support); Conceptualization (support); Writing-review & editing (support). **Rodrigo Ponce-Pérez:** Data curation (support); Validation (support); Conceptualization (support); Writing-review & editing (support); funding acquisition (support). **Kurt Eyink:** Data curation (support); Supervision (support); Validation (support); Conceptualization (support); Writing-review & editing (support); funding acquisition (support). **Jonathan Guerrero-Sánchez**: Data curation (support); Supervision (support); Validation (support); Conceptualization (support); Writing-review & editing (support); funding acquisition (support). **Joseph P. Corbett:** Data curation (lead); Supervision (lead); Validation (lead); Conceptualization (lead); Investigation (lead); Writing-review & editing (lead); funding acquisition (lead).

# DATA AVAILABILITY

The data that support the findings of this study are available from the corresponding author upon reasonable request.

# REFERENCES

[1] New Material Platform for Superconducting Transmon Qubits with Coherence Times Exceeding 0.3 Milliseconds | Nature Communications, https://www.nature.com/articles/s41467-021-22030-5.

[2] Towards Practical Quantum Computers: Transmon Qubit with a Lifetime Approaching 0.5 Milliseconds | Npj Quantum Information, https://www.nature.com/articles/s41534-021-00510-2.

[3] M. P. Bland et al., Millisecond lifetimes and coherence times in 2D transmon qubits, Nature **647**, 343 (2025).

[4] S. Ganjam et al., Surpassing millisecond coherence in on chip superconducting quantum memories by optimizing materials and circuit design, Nat. Commun. **15**, 3687 (2024).

[5] K. D. Crowley et al., Disentangling Losses in Tantalum Superconducting Circuits, Phys. Rev. X **13**, 041005 (2023).

[6] Chemical Profiles of the Oxides on Tantalum in State of the Art Superconducting Circuits - McLellan - 2023 - Advanced Science - Wiley Online Library, https://advanced.onlinelibrary.wiley.com/doi/full/10.1002/advs.202300921.

[7] Z. Ding, B. Zhou, T. Wang, L. Yang, Y. Wu, X. Cai, K. Xiong, and J. Feng, Stable and low loss oxide layer on α-Ta (110) film for superconducting qubits, J. Vac. Sci. Technol. B **42**, 022209 (2024).

[8] Y.-T. Cheng et al., In situ Al2O3 passivation of epitaxial tantalum and aluminum films enables long-term stability in superconducting microwave resonators, APL Quantum **3**, 016113 (2026).

[9] A. k. Anbalagan et al., Revealing the Origin and Nature of the Buried Metal-Substrate Interface Layer in Ta/Sapphire Superconducting Films, Adv. Sci. **12**, 2413058 (2025).

[10] A. P. McFadden, T. F. Q. Larson, S. Gill, A. V. Dixit, R. Simmonds, F. Lecocq, J. Oh, and L. Zhou, Interface-sensitive microwave loss in superconducting tantalum films sputtered on c-plane sapphire, Phys. Rev. Mater. **9**, 096201 (2025).

[11] A NEW STRUCTURE IN TANTALUM THIN FILMS | Applied Physics Letters | AIP Publishing, https://pubs.aip.org/aip/apl/article/7/3/51/66228/A-NEW-STRUCTURE-IN-TANTALUM-THIN-FILMS.

[12] Nucleation of Body-centered-cubic Tantalum Films with a Thin Niobium Underlayer | Journal of Vacuum Science & Technology A | AIP Publishing, https://pubs.aip.org/avs/jva/article/5/6/3408/246650/Nucleation-of-body-centered-cubic-tantalum-films.

[13] E. A. I. Ellis, M. Chmielus, and S. P. Baker, Effect of sputter pressure on Ta thin films: Beta phase formation, texture, and stresses, Acta Mater. **150**, 317 (2018).

[14] E. A. I. Ellis, M. Chmielus, S. Han, and S. P. Baker, Effect of sputter pressure on microstructure and properties of β-Ta thin films, Acta Mater. **183**, 504 (2020).

[15] R. C. C. Ward, E. J. Grier, and A. K. Petford-Long, MBE growth of (1 1 0) refractory metals on a-plane sapphire, J. Mater. Sci. Mater. Electron. **14**, 533 (2003).

[16] H. Jia, B. zhou, T. Wang, Y. Wu, L. Yang, Z. Ding, S. Li, X. Cai, K. Xiong, and J. Feng, Investigation of the deposition of α-tantalum (110) films on a-plane sapphire substrate by molecular beam epitaxy for superconducting circuit, J. Vac. Sci. Technol. B **41**, 052210 (2023).

[17] Epitaxial α-Ta (110) Film on a-Plane Sapphire Substrate for Superconducting Qubits on Wafer Scale - IOPscience, https://iopscience.iop.org/article/10.35848/1347-4065/acfde6/meta?casa_token=JxaJxSIP7wAAAAAA:7efLbML7Lnq6zOrX_qrMAElXUbekhi

McgN9OKvP9vQGe8ufQk2zW3ArzJBNIGTVokUvek1TKVXTMdOxtIPZ3FjCoROlv&casa_token=L0lCib3bA4QAAAAA:_lt3LvBxQOWLVuQQdAfVzkejR93Tp3REtDaMvz9L42byVGOjkbFtAhZJyhoraPFzD8WWbKFcDXvFrMloCiDOOqOk13kj.

[18] L. N. Majer, S. Smink, W. Braun, B. Fenk, V. Harbola, B. Stuhlhofer, H. Wang, P. A. van Aken, J. Mannhart, and F. V. E. Hensling, α-Ta films on c-plane sapphire with enhanced microstructure, APL Mater. **12**, 091108 (2024).

[19] S. Gnanarajan, S. K. H. Lam, and A. Bendavid, Coexistence of epitaxial Ta(111) and Ta(110) oriented magnetron sputtered thin film on c-cut sapphire, J. Vac. Sci. Technol. A **28**, 175 (2010).

[20] L. D. Alegria, A. Abelson, E. Kim, S. Im, P. M. Voyles, V. Lordi, J. L. DuBois, and Y. J. Rosen, Growth and structure of alpha-Ta films for quantum circuit integration, J. Appl. Phys. **137**, 044402 (2025).

[21] A Thickness-Dependence Study on Structure, Oxidation, and Critical Temperature Scaling of α-Ta(111) Thin Films for Qubit Application | AVS Quantum Science | AIP Publishing, https://pubs.aip.org/avs/aqs/article/8/3/036802/3399686?casa_token=Pekd7lT_f14AAAAA:QtrcklxK4BgXAgkl5z6ONPAzcfALyky2IiK6iuIEDOPEc3b2diLTnXGpgbxarLyRZuO5P0j9.

[22] High Temperature Epitaxial Growth and Structure of Nb Films on α–Al2O3(0001) | Journal of Materials Research | Cambridge Core, https://www.cambridge.org/core/journals/journal-of-materials-research/article/abs/high-temperature-epitaxial-growth-and-structure-of-nb-films-on-al2o30001/4843E3FEE7CAD0E95ADB43E27C07394E.

[23] M. O. Eji, T. J. Kirkpatrick, T. J. Cawein, and J. P. Corbett, Growth Phase Map of α and \b{eta} Tantalum as a Function of Growth Temperature and Oxygen Partial Pressure, arXiv:2610.35768.

[24] Back-to-Basics Tutorial: X-Ray Diffraction of Thin Films | Journal of Electroceramics | Springer Nature Link, https://link.springer.com/article/10.1007/s10832-021-00263-6.

[25] M. Birkholz, Thin Film Analysis by X-Ray Scattering (John Wiley & Sons, 2006).

[26] X-Ray Analysis of Thin Films and Multilayers - IOPscience, https://iopscience.iop.org/article/10.1088/0034-4885/59/11/001/meta?casa_token=QR8UMBLPhLoAAAAA:IXoun0agVoeTsklTXkOQEnxhsor5jbBooC1f3goW1Q4gxblccUYFj0Qv3EUOZJ1FvgX_XbSVTdkrtnQk-bXsTwhL0hM.

[27] L. D. Alegria, D. M. Tennant, K. R. Chaves, J. R. I. Lee, S. R. O’Kelley, Y. J. Rosen, and J. L. DuBois, Two-level systems in nucleated and non-nucleated epitaxial alpha-tantalum films, Appl. Phys. Lett. **123**, 062601 (2023).

[28] S. G. Jones, N. Materise, K. W. Leung, J. C. Weber, B. D. Isakov, X. Chen, J. Zheng, A. Gyenis, B. Jaeck, and C. R. H. McRae, Grain size in low loss superconducting Ta thin films on c axis sapphire, J. Appl. Phys. **134**, 144402 (2023).

[29] G. Marcaud et al., Low-loss superconducting resonators fabricated from tantalum films grown at room temperature, Commun. Mater. **6**, 182 (2025).

[30] E. V. Zikiy et al., Tantalum as a base material for superconducting integrated circuits, Commun. Mater. **7**, 244 (2026).

[31] A. R. Wildes, J. Mayer, and K. Theis-Bröhl, The growth and structure of epitaxial niobium on sapphire, Thin Solid Films **401**, 7 (2001).

[32] I. G. Batyrev, A. Alavi, and M. W. Finnis, Equilibrium and adhesion of Nb/sapphire: The effect of oxygen partial pressure, Phys. Rev. B **62**, 4698 (2000).

[33] J. W. Arblaster, Thermodynamic Properties of Tantalum, J. Phase Equilibria Diffus. **39**, 255 (2018).

[34] M. Wojdyr, Fityk : a general-purpose peak fitting program, J. Appl. Crystallogr. **43**, 1126 (2010).

[35] Ab Initio Molecular-Dynamics Simulation of the Liquid-Metal--Amorphous-Semiconductor Transition in Germanium | Phys. Rev. B, https://journals.aps.org/prb/abstract/10.1103/PhysRevB.49.14251.

[36] G. Kresse and J. Furthmüller, Efficient iterative schemes for ab initio total-energy calculations using a plane-wave basis set, Phys. Rev. B **54**, 11169 (1996).

[37] Projector Augmented-Wave Method | Phys. Rev. B, https://journals.aps.org/prb/abstract/10.1103/PhysRevB.50.17953.

[38] Generalized Gradient Approximation Made Simple | Phys. Rev. Lett., https://journals.aps.org/prl/abstract/10.1103/PhysRevLett.77.3865.

[39] J. Chen, D. Sharapa, and P. N. Plessow, Stability and formation of hydroxylated $\ensuremath{\alpha}\text{\ensuremath{-}}{\mathrm{Al}}_{2}{\mathrm{O}}_{3}(0001)$ surfaces at high temperatures, Phys. Rev. Res. **4**, 013232 (2022).

[40] Comment on “Twin Symmetry Texture of Energetically Condensed Niobium Thin Films on Sapphire Substrates (a-Plane Al2O3)” [J. Appl. Phys. 110, 033523 (2011)] | Journal of Applied Physics | AIP Publishing, https://pubs.aip.org/aip/jap/article/112/1/016101/213587.

[41] Growth of Single-Crystal Metal Superlattices in Chosen Orientations - IOPscience, https://iopscience.iop.org/article/10.1088/0305-4608/12/6/001/meta?casa_token=8zFWNxBAIg0AAAAA:QHmepzJLfnvwMwck75sdFnwylJcdfLRYJ-6ktZ6elgzwjjjwnVdLUthMFHw4nl11j58owLPJer0c1UWkfi4uZubQ_pU.

[42] Twin Symmetry Texture of Energetically Condensed Niobium Thin Films on Sapphire Substrate (a-Plane Al2O3) | Journal of Applied Physics | AIP Publishing, https://pubs.aip.org/aip/jap/article/110/3/033523/976771?casa_token=EIbZaBCVOpQAAAAA:l9Yr2kjEKODahqp_fBnuNr2fqnIo7vroHc7AQaV0wN4jSkQ9ctRZTO9REQpG8P_ALvKKuIKC.

[43] A. L. Ravensburg, R. Brucas, D. Music, L. Spode, G. K. Pálsson, P. Svedlindh, and V. Kapaklis, Epitaxy enhancement in oxide/tungsten heterostructures by harnessing the interface adhesion, Appl. Phys. A **130**, 74 (2024).

[44] I. Petrov, P. B. Barna, L. Hultman, and J. E. Greene, Microstructural evolution during film growth, J. Vac. Sci. Technol. A **21**, S117 (2003).

[45] Structure Evolution During Processing of Polycrystalline Films | Annual Reviews, https://www.annualreviews.org/content/journals/10.1146/annurev.matsci.30.1.159.

[46] A. Gibaud, D. F. McMorrow, and P. P. Swaddling, Determination of the X-ray scattering lineshape from a Nb thin film using synchrotron radiation, J. Phys. Condens. Matter **7**, 2645 (1995).

[47] A. Gibaud, R. A. Cowley, D. F. McMorrow, R. C. C. Ward, and M. R. Wells, High-resolution x-ray-scattering study of the structure of niobium thin films on sapphire, Phys. Rev. B **48**, 14463 (1993).

[48] P. F. Miceli and C. J. Palmstro/m, X-ray scattering from rotational disorder in epitaxial films: An unconventional mosaic crystal, Phys. Rev. B **51**, 5506 (1995).

[49] V. M. Kaganer, R. Köhler, M. Schmidbauer, R. Opitz, and B. Jenichen, X-ray diffraction peaks due to misfit dislocations in heteroepitaxial structures, Phys. Rev. B **55**, 1793 (1997).

[50] B. Wölfing, K. Theis-Bröhl, C. Sutter, and H. Zabel, AFM and x-ray studies on the growth and quality of Nb(110) on, J. Phys. Condens. Matter **11**, 2669 (1999).

[51] E. J. Grier, M. L. Jenkins, A. K. Petford-Long, R. C. C. Ward, and M. R. Wells, Misfit dislocations of epitaxial (110) niobium$\|$ $(11\bar{2}0)$ sapphire interfaces grown by molecular beam epitaxy, Thin Solid Films **358**, 94 (2000).

[52] G. Yu, X. Hu, X. Wang, Y. Zong, and X. Xu, Characterization of low angle grain boundary in large sapphire crystal grown by the Kyropoulos method, J. Cryst. Growth **405**, 59 (2014).

[53] J. W. Edwards, R. Speiser, and H. L. Johnston, High Temperature Structure and Thermal Expansion of Some Metals as Determined by X-Ray Diffraction Data. I. Platinum, Tantalum, Niobium, and Molybdenum, J. Appl. Phys. **22**, 424 (1951).

[54] W. M. Yim and R. J. Paff, Thermal expansion of AlN, sapphire, and silicon, J. Appl. Phys. **45**, 1456 (1974).

[55] V. Pishchik, L. A. Lytvynov, and E. R. Dobrovinskaya, Sapphire: Material, Manufacturing, Applications (Springer US, Boston, MA, 2009).

[56] S. P. Garg, N. Krishnamurthy, A. Awasthi, and M. Venkatraman, The O-Ta (Oxygen-Tantalum) system, J. Phase Equilibria **17**, 63 (1996).

[57] R. Knepper, B. Stevens, and S. P. Baker, Effect of oxygen on the thermomechanical behavior of tantalum thin films during the $\beta$–$\alpha$ phase transformation, J. Appl. Phys. **100**, 123508 (2006).

[58] L. H. de Almeida, K. C. C. Pires, C. R. Grandini, and O. Florêncio, Measurement of oxygen atom diffusion in Nb and Ta by anelastic spectroscopy, Mater. Res. **8**, 239 (2005).

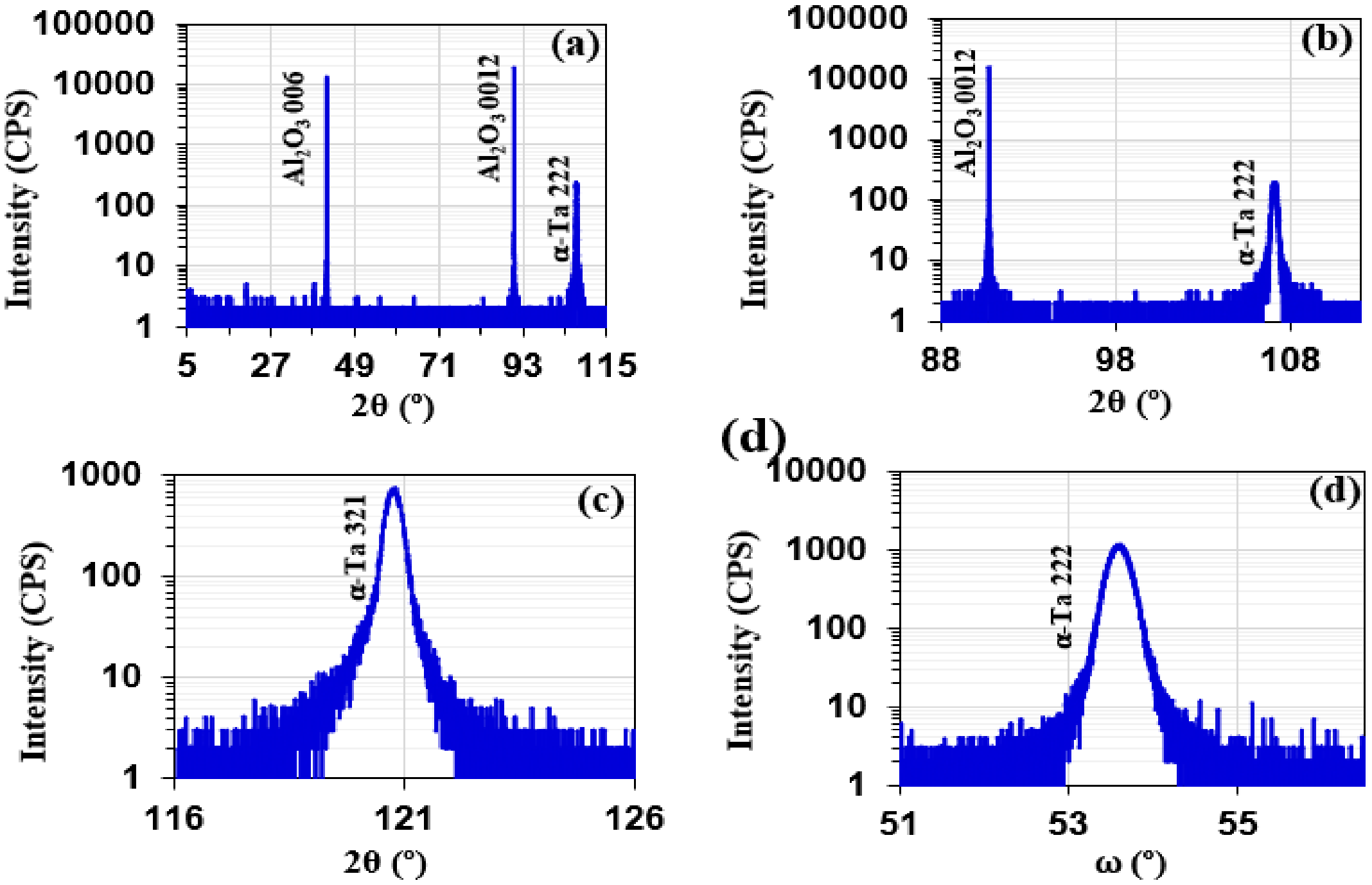

*Figure 1 XRD of the α-Ta(111) film on c-plane sapphire (25 h anneal). (a) Symmetric θ–2θ scan showing the $Al_2O_3$ 0006 and 00012 reflections at 41.70° and 90.76° and the α-Ta 222 reflection at 107.14°. (b) Region around α-Ta 222. (c) Asymmetric coupled scan through α-Ta 321. (d) Rocking curve of α-Ta 222, FWHM 0.278°.*

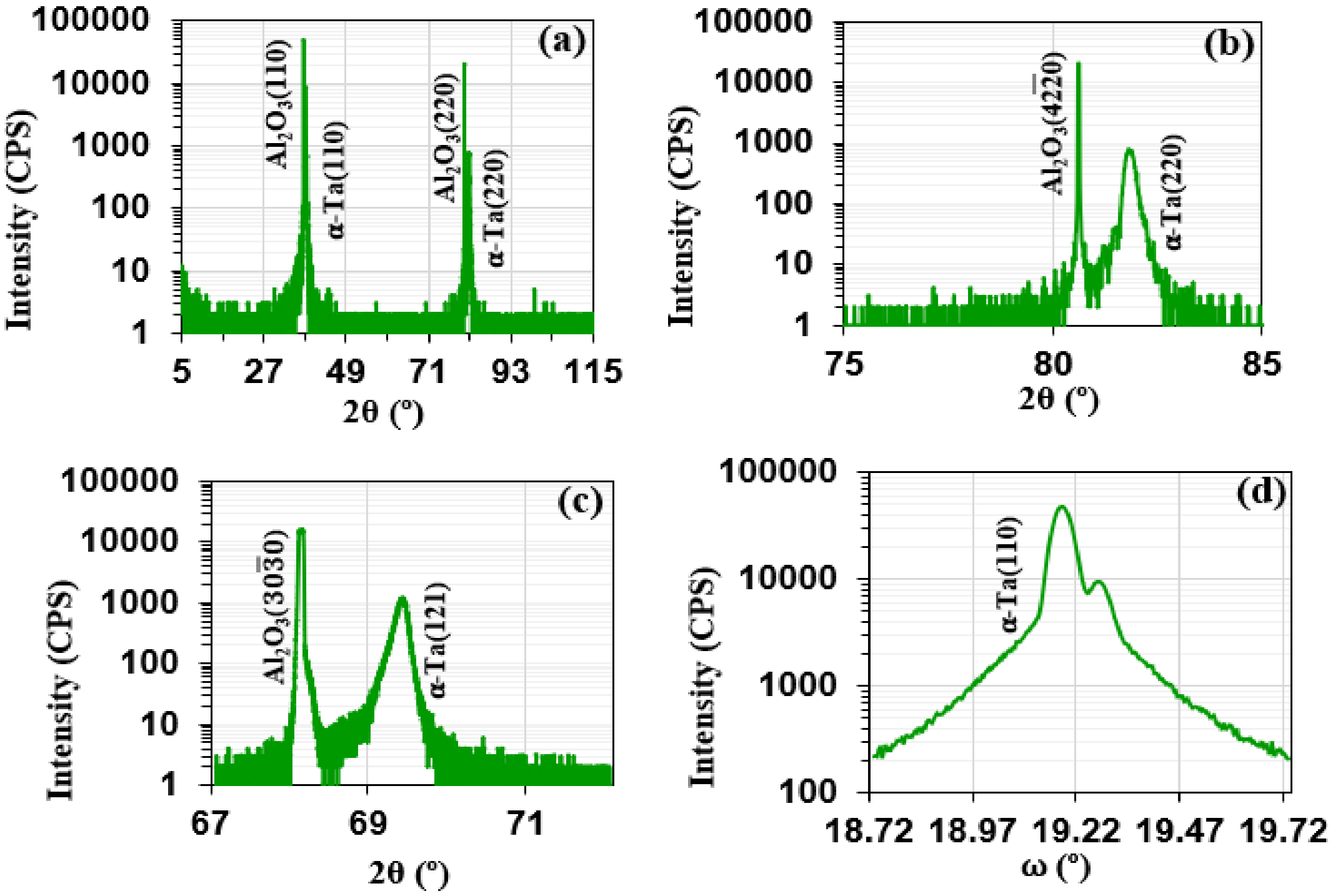

*Figure 2 XRD of the α-Ta(110) film on a-plane sapphire (15 h anneal). (a) Symmetric $\theta$–$2\theta$ scan showing the $Al_2O_3$ $11\bar{2}0$ and $22\bar{4}0$ reflections and the α-Ta 110 and 220 reflections. (b) Region around α-Ta 220. (c) Asymmetric coupled scan containing the $Al_2O_3$ $30\bar{3}0$ and α-Ta 121 reflections. (d) Rocking curve of α-Ta 110 showing a coherent component with FWHM 0.057°, a satellite at $\Delta\omega \approx +0.08°$, and a diffuse base.*

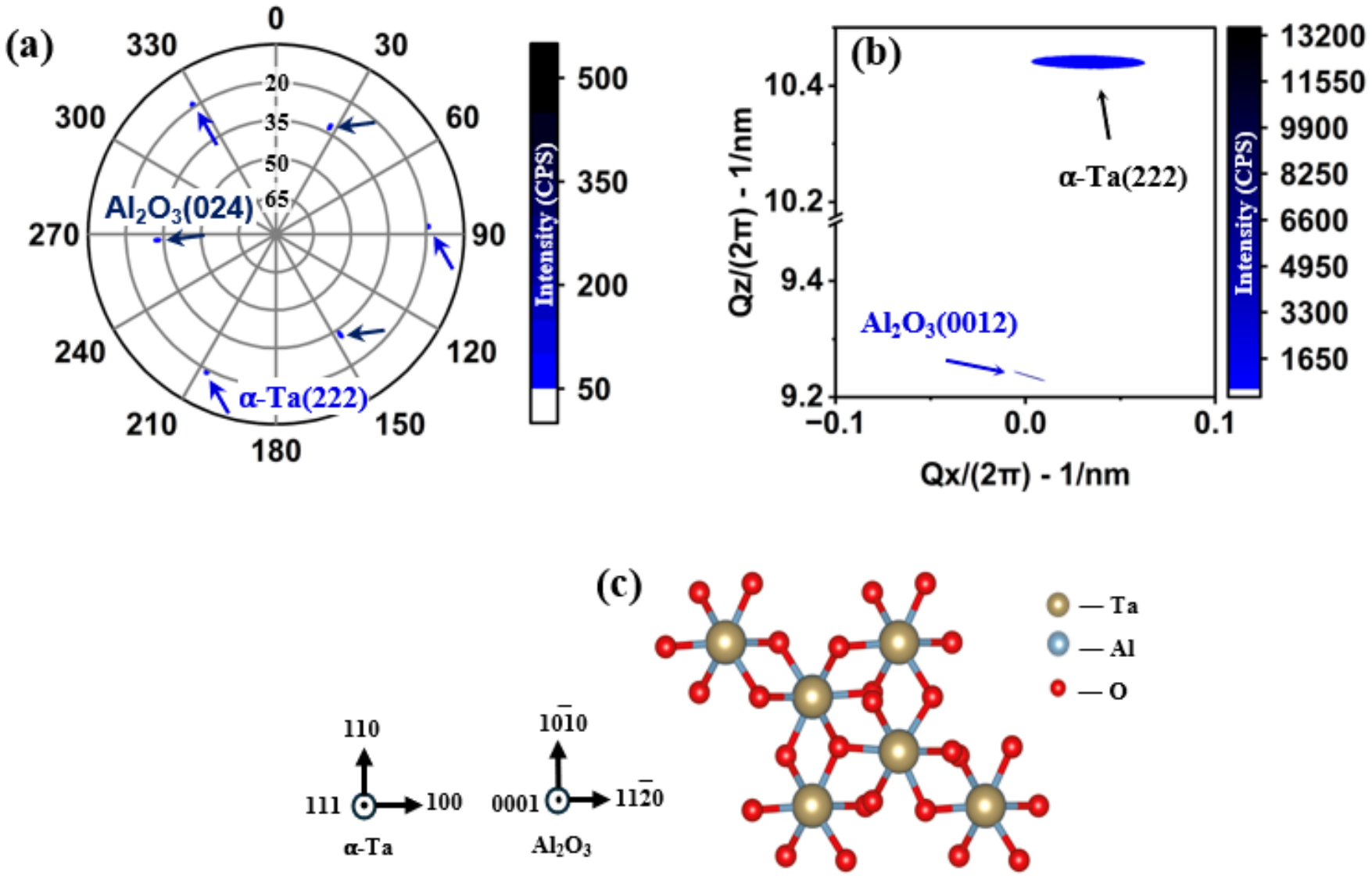

Figure 3 In-plane structure of the α-Ta(111) film. (a) Pole figure combining the α-Ta {222} reflections (blue arrows), with the specular pole at the center ($\alpha = 90°$) and the inclined triad at $\alpha = 19.5°$, and the $Al_2O_3$ 024 reflections (dark blue arrows) at $\alpha = 32.4°$. The two triads are rotated by 60° in azimuth. The radial coordinate is the instrument tilt $\alpha$, measured from the sample surface with $\alpha = 90°$ at the center; the corresponding pole tilt from the surface normal is $\psi = 90° - \alpha$. (b) Reciprocal space map about α-Ta 222 and $Al_2O_3$ 00012. (c) Top view of the DFT model.

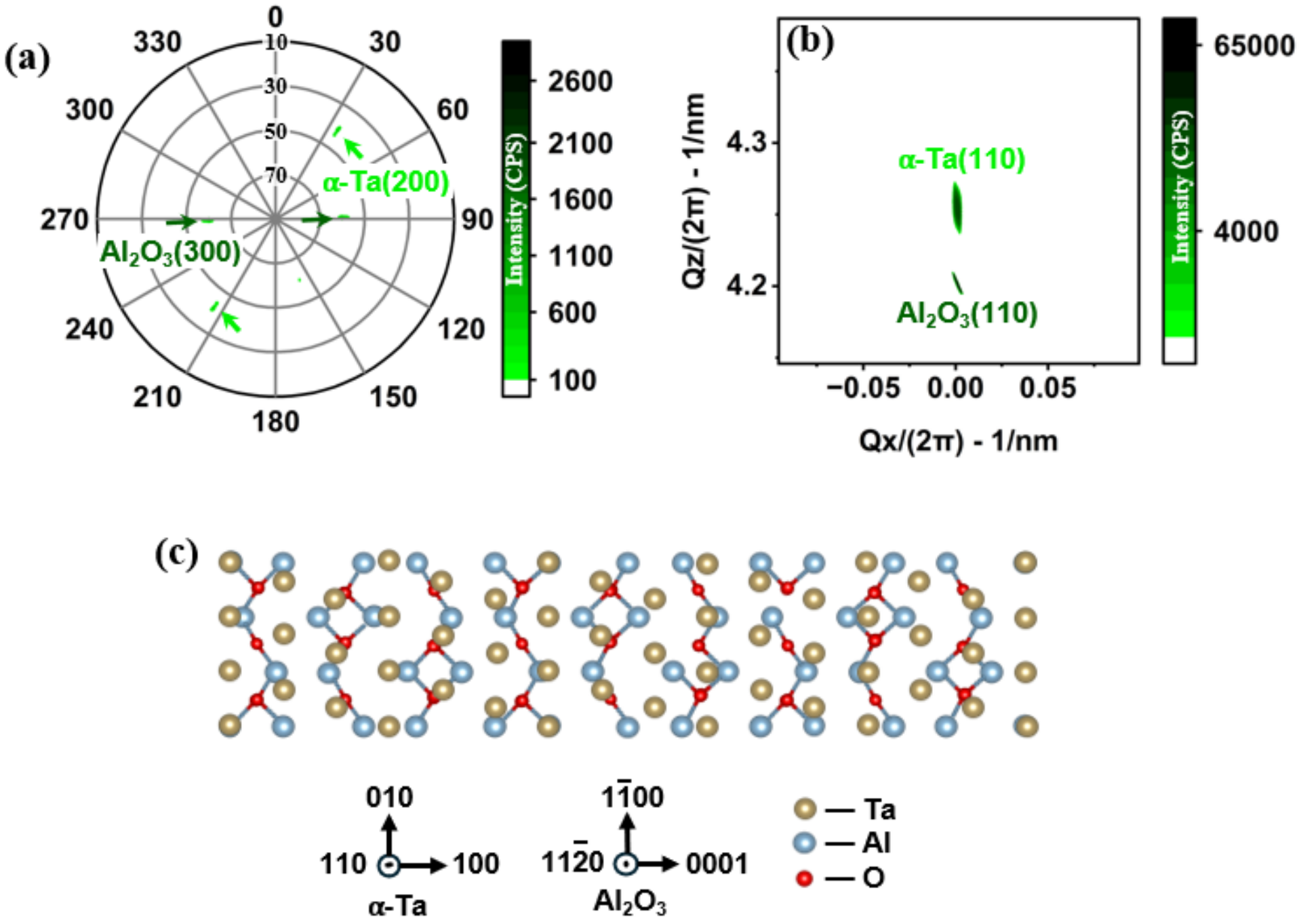

Figure 4 In-plane structure of the α-Ta(110) film. (a) Pole figure combining the α-Ta 200 (light green arrows) and $Al_2O_3$ $30\bar{3}0$ (dark green arrows) reflections, with poles at $\alpha = 45°$ and $60°$, respectively; the α-Ta and substrate pole pairs are offset by $52° \pm 2°$ in azimuth (54.7° expected). The radial coordinate is the instrument tilt $\alpha$, measured from the sample surface with $\alpha = 90°$ at the center; the corresponding pole tilt from the surface normal is $\psi = 90° - \alpha$. (b) Reciprocal space map about α-Ta 110 and $Al_2O_3$ $11\bar{2}0$. (c) Top view of the DFT model.

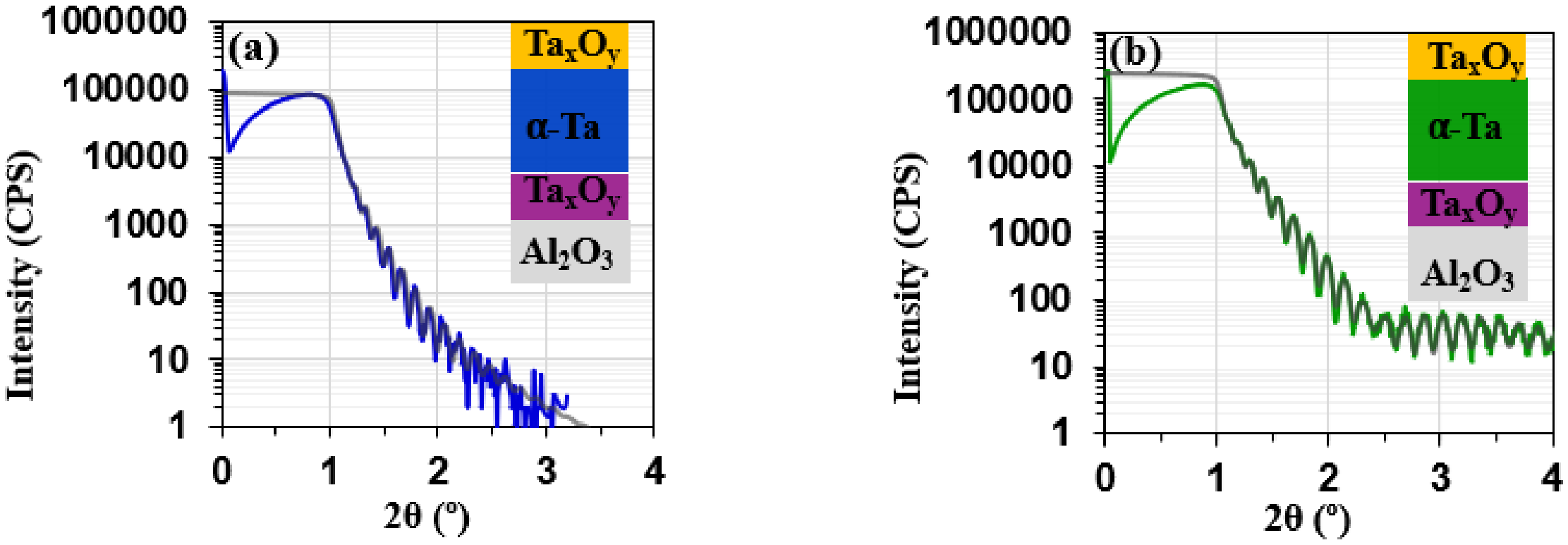

| Material | Thickness (nm) | Density ($g/cm^3$) | Roughness (nm) |
| --- | --- | --- | --- |
| $Ta_xO_y$ | 1.46±0.19 | 5.09±0.4 | 1.49±0.05 |
| Ta | 56.85±0.15 | 12.23±0.2 | 1.39±0.13 |
| $Ta_xO_y$ | 2.05±0.2 | 8.34±0.2 | 0.58±0.2 |
| $Al_2O_3$ | ∞ | 3.98 | 1.74±0.08 |

| Material | Thickness (nm) | Density ($g/cm^3$) | Roughness (nm) |
| --- | --- | --- | --- |
| $Ta_xO_y$ | 1.909±0.01 | 5.54±0.03 | 0.276±0.01 |
| Ta | 46.63±0.06 | 12.03±0.16 | 0.407±0.018 |
| $Ta_xO_y$ | 1.940±0.02 | 10.93±0.14 | 0.582±0.014 |
| $Al_2O_3$ | ∞ | 3.97988 | 0.557±0.004 |

Figure 5 XRR of (a) the α-Ta(111) film and (b) the α-Ta(110) film, with three-layer fits (gray) and schematic layer models. Fitted thickness, density, and roughness of each layer for (c) the (111) film and (d) the (110) film.

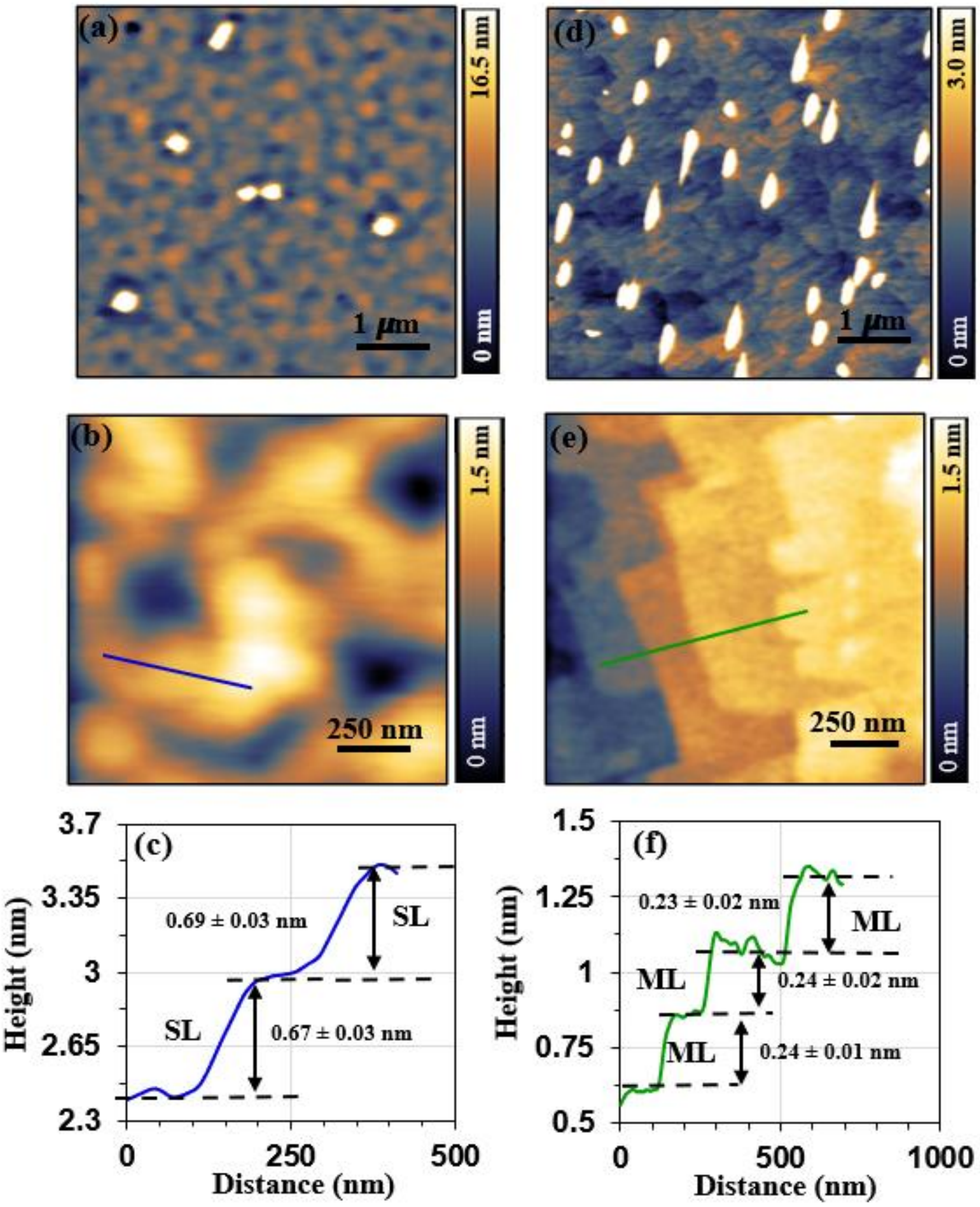

Figure 6 Contact-mode AFM of (a–c) the α-Ta(111) film and (d–f) the α-Ta(110) film. (a, d) 5 μm × 5 μm topographs. (b, e) 1 μm × 1 μm topographs with the positions of the line profiles. (c) Line profile from (b) showing bunched steps of 0.67 and 0.69 nm, corresponding to seven (222) spacings. (f) Line profile from (e) showing monolayer (ML) steps of 0.23, 0.24, and 0.24 nm.

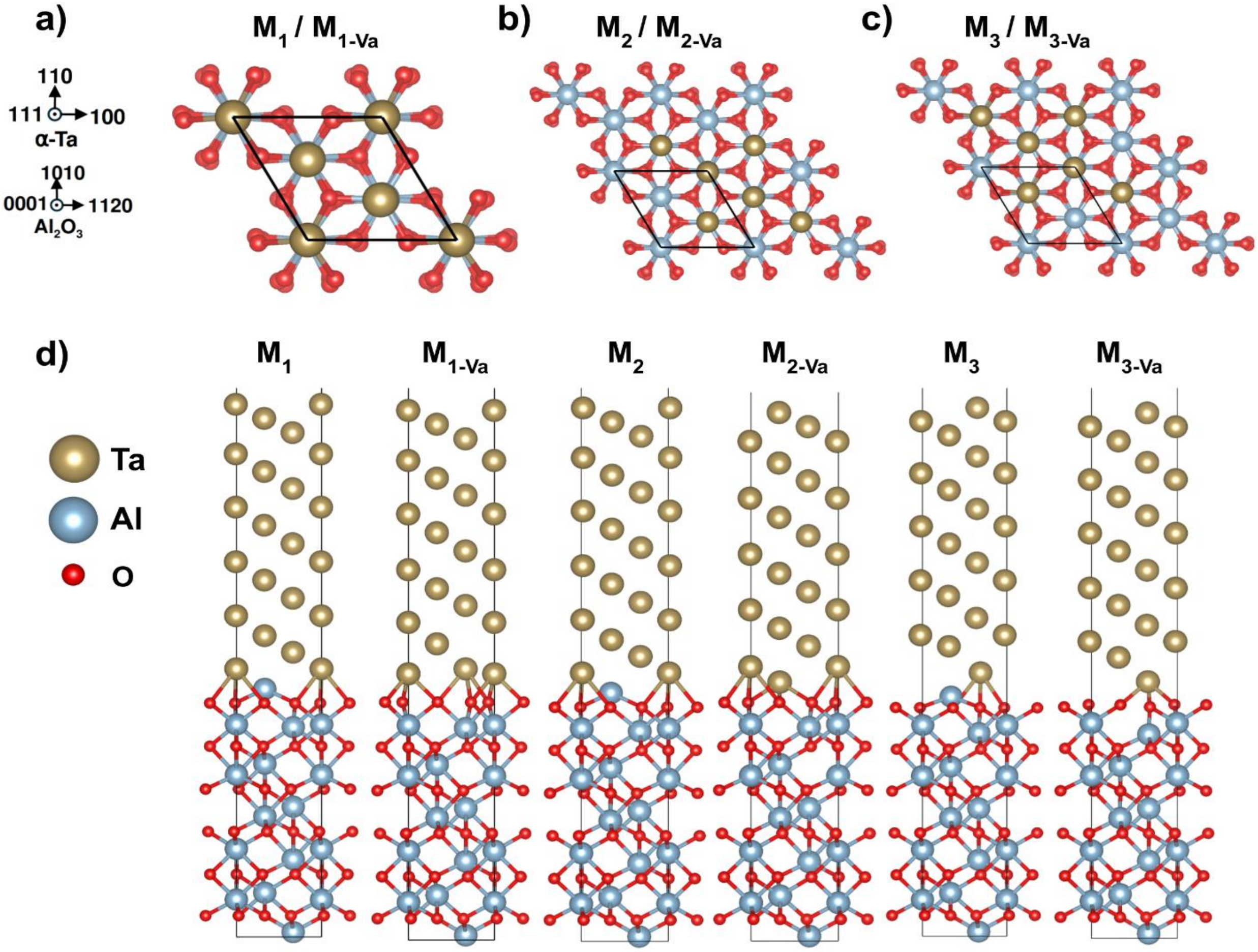

Figure 7 Structural configurations considered for the epitaxial growth of α-Ta(111) on the $Al_2O_3$ substrate. (a–c) shows top view of the three different placement configurations ($M_1$, $M_2$, and $M_3$); (d) shows side view of all six interface models, including the corresponding systems with an aluminum vacancy ($M_{1-Va}$, $M_{2-Va}$, and $M_{3-Va}$). The models represent the relaxed atomic configurations at the interface, depending on the placement configuration and the presence or absence of a surface vacancy.

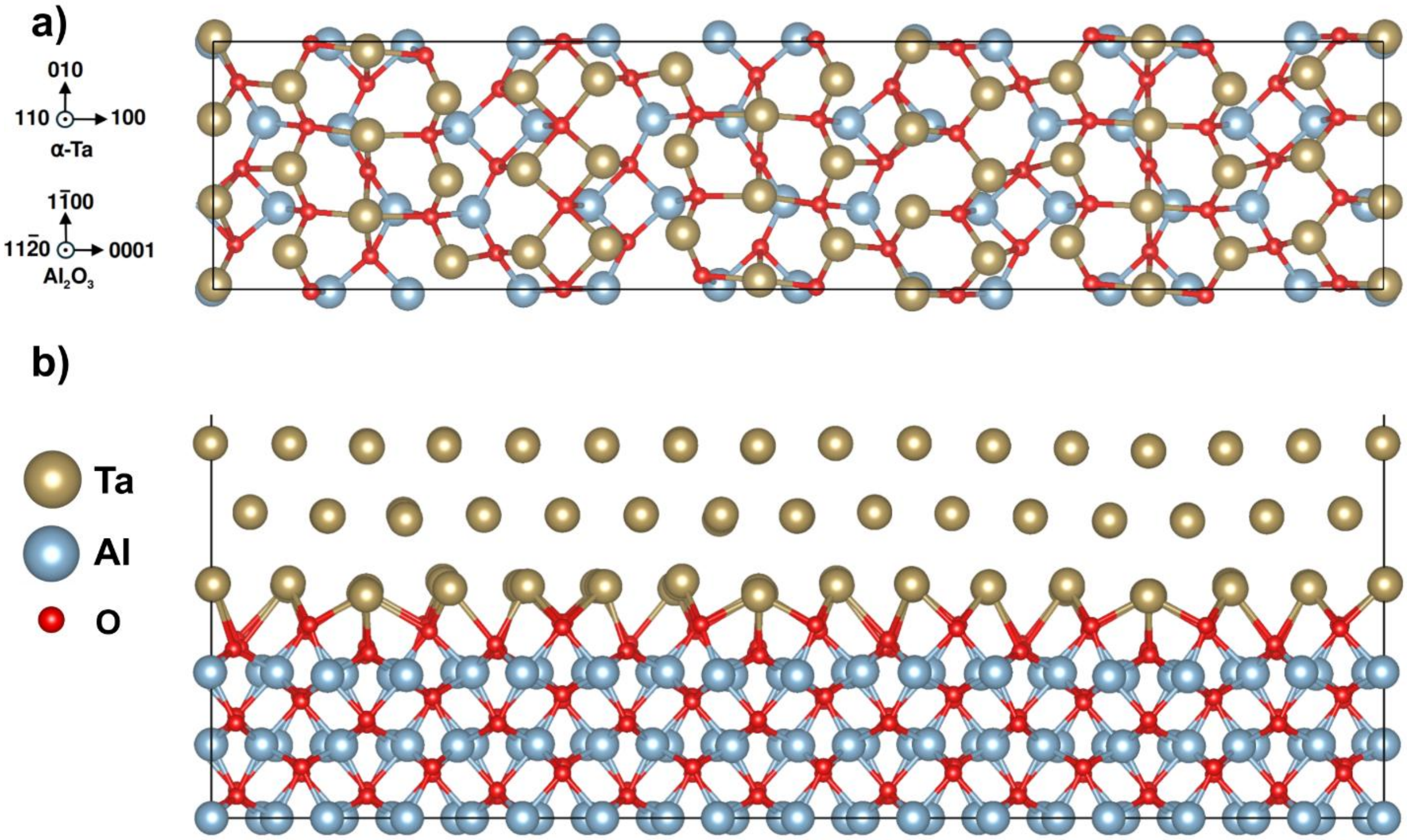

Figure 8 Structural configurations considered for the epitaxial growth of α-Ta (110) rotated ~35° on the $Al_2O_3$ $(11\bar{2}0)$ substrate. (a) shows top view of the interface, (b) shows side view of the interface.

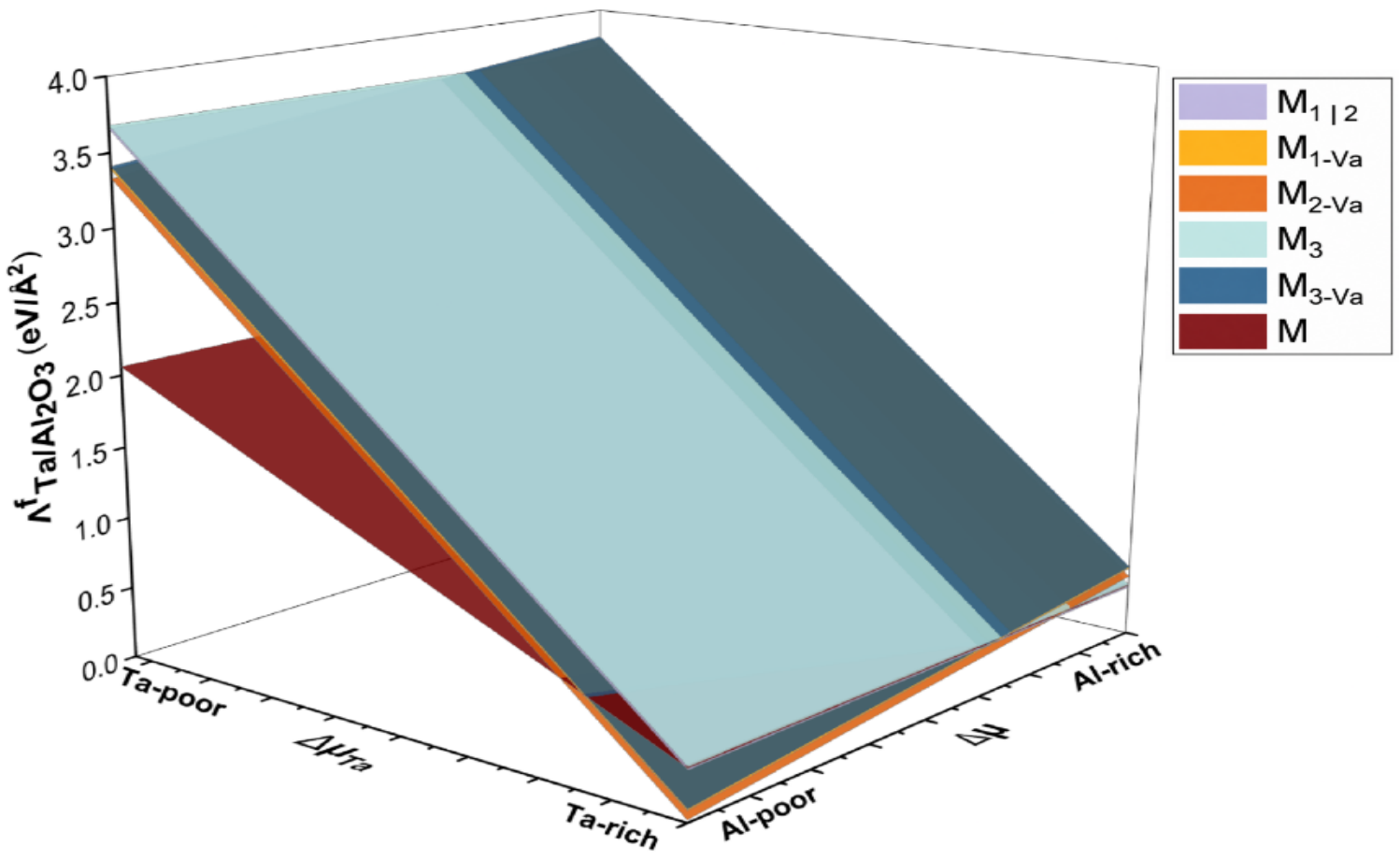

Figure 9 Interface formation energy represented in 3D as a function of the chemical potential variation of $Al_2O_3$ defined as and Ta. The plane spans four thermodynamic conditions at the interface: Ta-poor/Al-poor, Ta-poor/Al-rich, Ta-rich/Al-poor, and Ta-rich/Al-rich. This representation allows the visualization of how the interfacial energy responds to different chemical environments relevant to epitaxial growth and processing conditions. The plot includes the interfacial formation energies for all the designed systems.

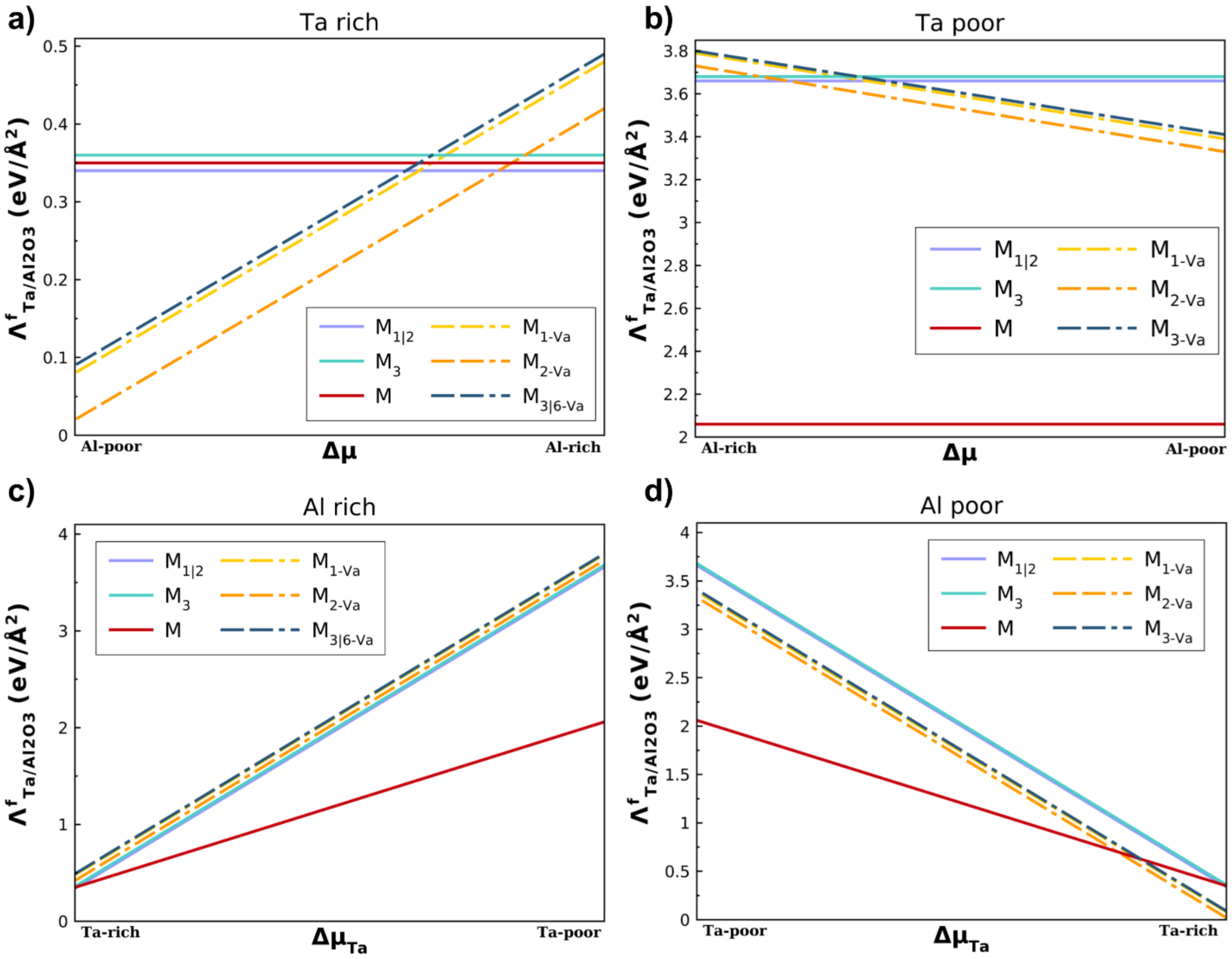

Figure 10 Interface formation energy as function of the allowed chemical potential differences.

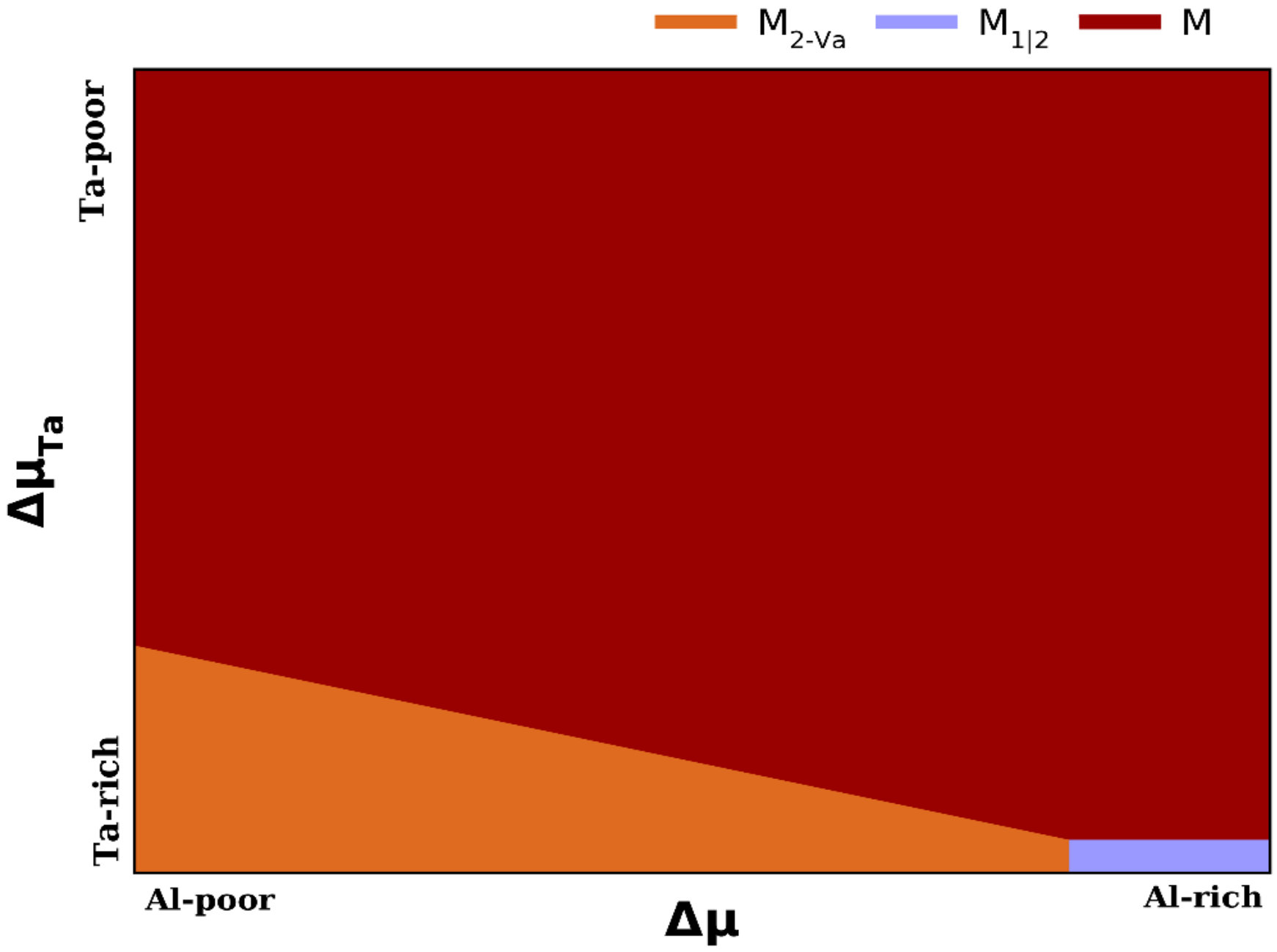

Figure 11 Phase diagram of the $\alpha$-Ta/$Al_2O_3$ interface, showing the model with the lowest interface formation energy as a function of the chemical potential variations of Ta and $Al_2O_3$.

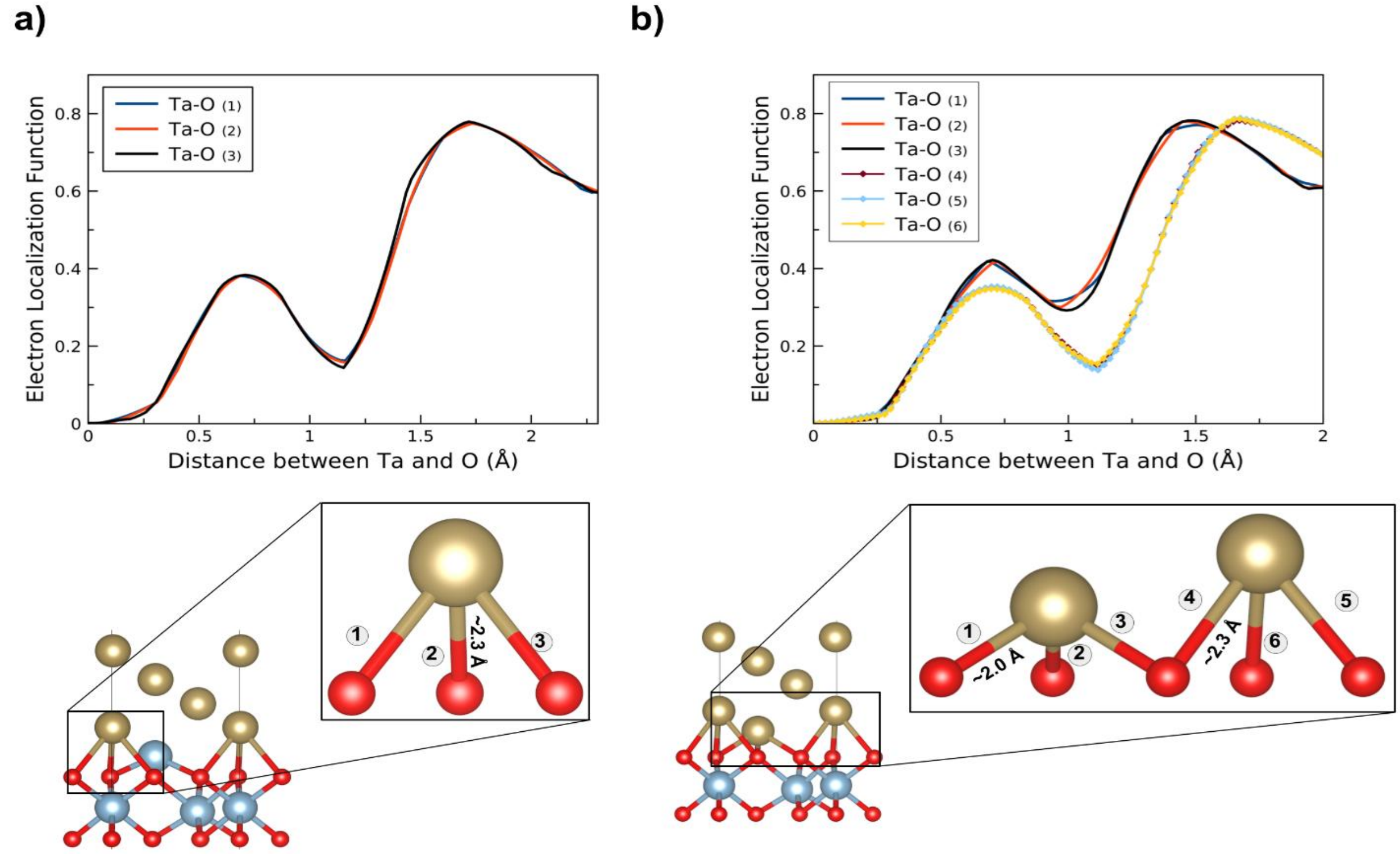

*Figure 12 ELF profiles for the α-Ta/$Al_2O_3$ interface. (a) ELF curves for system $M_{1|2}$ showing the interaction between a Ta atom and three neighboring oxygen atoms. (b) ELF curves for system $M_{2-Va}$, displaying two distinct Ta atoms, each with three oxygen atoms. The ELF profiles reveal differences in electron localization and bonding character between the systems, highlighting the effect of the aluminum vacancy on the chemical environment at the interface.*

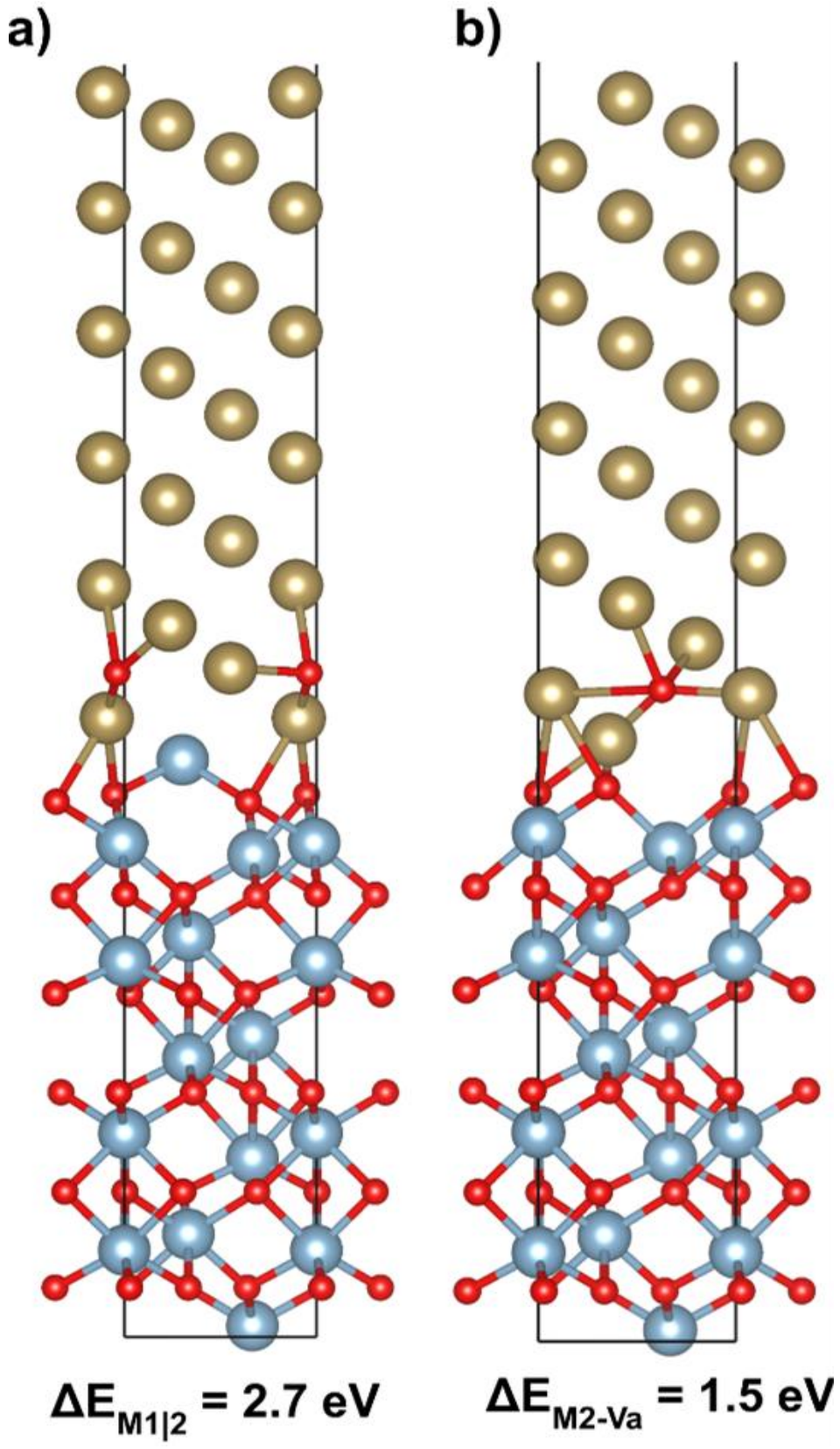

Figure 13 Final relaxed configurations of the systems used to evaluate hypothetical oxygen diffusion into the Ta film. (a) $M_{1|2}$ and (b) $M_{2-Va}$ systems, each containing one oxygen atom inserted into the top layers of Ta. The structures illustrate the atomic response after full relaxation. These configurations were found to be energetically unfavorable compared to the original interface models, with energy increases of approximately 2.7 eV and 1.5 eV, respectively.